%% file: main.tex
\newif\ifsubmission
\submissiontrue
\newif\ifmarkup
\markuptrue
\ifsubmission
\documentclass[12pt,journal,draftclsnofoot,onecolumn]{IEEEtran}
\else
\documentclass[journal]{IEEEtran}
\fi
\IEEEoverridecommandlockouts
\usepackage{cite}
\usepackage[nolist,nohyperlinks]{acronym}
\usepackage{overpic}
\usepackage{amsmath,amssymb,amsfonts,bm}
\usepackage{graphicx}
\usepackage{textcomp}
\usepackage{xcolor}
\usepackage{float}
\usepackage{amsthm}
\usepackage[caption=false,font=footnotesize,labelformat=simple]{subfig}

\usepackage{epstopdf}
\usepackage{adjustbox}
\usepackage{stfloats}
\usepackage{multirow}
\usepackage{multicol}
\usepackage{soul}
\usepackage{algorithm}
\usepackage{algpseudocode}
\usepackage{enumitem}
\usepackage{tabularx}
\usepackage{array}
\usepackage{booktabs}

\usepackage{url}
\usepackage{comment}

\usepackage{tikz}
\usetikzlibrary{positioning,arrows.meta,fit,backgrounds,calc}

\definecolor{revcolor}{RGB}{0,82,204}
\newif\ifrevnotes
\revnotestrue
\ifmarkup
  \newcommand{\rev}[1]{{\color{revcolor}#1}}
  \newcommand{\revnote}[1]{\ifrevnotes{\footnotesize\color{red}[Note: #1]}\fi}
\else
  \newcommand{\rev}[1]{#1}
  \newcommand{\revnote}[1]{}
\fi
\ifsubmission
  \newcommand{\sfw}{0.6\columnwidth}
\else
  \newcommand{\sfw}{\columnwidth}
\fi

\ifmarkup
\else
  
\fi

\theoremstyle{plain}

\newcommand{\vect}[1]{\mathbf{#1}}

\newcommand{\TopORU}{\textsc{TopO-RU}}

\newcommand{\Repair}{\textsc{Repair}}
\newcommand{\Tokenize}{\textsc{Tokenize}}

\begin{document}
\input{acronyms}

\title{Transformer-Based RL for Energy-Aware Joint Radio, Fronthaul and Cloud Resource Orchestration in O-RAN Cell-Free Massive MIMO Networks
\thanks{ The authors are with the Department of Communication Systems, KTH Royal Institute of Technology, Stockholm, Sweden E-mail:
        \{yunquan, iameer, qichenw, oatopal, cavdar\}@kth.se
\\ This work has been part of 6G-SUSTAIN: Sensing Integrated Elastic 6G Networks for Sustainability project funded by Vinnova in Sweden, and partially funded by the project ``Celtic-Next project RAI-6Green: Robust and AI Native 6G for Green Networks'' with project-id: C2023/1-9 also by Vinnova in Sweden. This work was supported by the Swedish Innovation Agency  (VINNOVA) through the SweWIN center (2023-00572).
}
}

\author{Yunquan Chen,  Irshad Ahmad Meer, Qichen Wang, Ozan Alp Topal, and Cicek Cavdar%
}

\maketitle

\begin{abstract}
Implementing cell-free massive \ac{MIMO} on top of \ac{ORAN} enables joint orchestration of radio, fronthaul, and cloud resources, unlocking significant energy savings. The orchestration must be scalable and decide within hundreds of milliseconds to maximize energy savings without degrading the quality of service. We propose \ac{EACTRL}, an orchestrator that jointly manages \ac{RF} chains, optical network units, and radio and cloud processors. For given \ac{SE} targets, \ac{EACTRL} learns energy-efficient policies controlling user–\ac{ORU} association and antenna activation at each \ac{ORU}. Transformer embeddings let a single trained model serve diverse network configurations, e.g., different numbers of \acp{ORU} and \acp{UE} and different \ac{SE} targets, which improves scalability and reduces model training energy. Numerical results show that, compared to a \ac{MLP}-based \ac{RL} benchmark trained separately for each configuration, \ac{EACTRL} attains comparable power consumption with a small reduction in SE-target satisfaction rate at higher loads, while reducing the total training time for 22 configurations by $86.3\%$. \ac{EACTRL} achieves the highest power consumption savings among the fast-decision-making benchmarks and approaches the non-scalable optimization-based benchmark in low-load scenarios.

\end{abstract}

\begin{IEEEkeywords}
cell-free massive MIMO, energy efficiency, O-RAN, resource allocation, reinforcement learning, proximal policy optimization (PPO), transformer
\end{IEEEkeywords}

\acresetall
\section{Introduction}
Providing consistently high service quality across a network requires more than increasing peak transmission rates; it also calls for effective coordination among distributed radio resources. As a promising architecture for future communication networks, cell-free massive \ac{MIMO} addresses this need by allowing geographically distributed \acp{ORU} to jointly serve \acp{UE} over shared time-frequency resources. Instead of restricting each \ac{UE}’s service to a single cell, this architecture exploits macro-diversity to reduce location-dependent performance disparities and improve service for \acp{UE} near conventional cell edges \cite{cell-free-book}. Supporting such an architecture, however, requires an extensive infrastructure of radio equipment, fronthaul connections, and processing resources. If these resources remain active irrespective of service demands, their combined power consumption can become substantial \cite{ericsson_2022_energy_5g}.
To address this issue, considerable research effort has been devoted to improving the energy efficiency of cell-free massive \ac{MIMO} networks. In this work, we consider \ac{ETE} network power consumption, including radio, optical fronthaul, and processing power, following the modeling approach in \cite{ozlem_jsac}. This scope differs from \cite{10753361}, which focuses on radio-site energy efficiency, and \cite{10113887}, which does not account for the impact of antenna count on processing and fronthaul power consumption. Since radio-side decisions also change fronthaul and processing demands, we consider these components jointly to minimize the total network power consumption, which is closer to practical network operation.

\ac{ORAN} provides an architectural basis for this joint control through open interfaces, virtualized processing, and intelligent resource orchestration \cite{ozlem_jsac}. Although many resource allocation methods have been proposed in recent years for cell-free massive \ac{MIMO} under the \ac{ORAN} framework~\cite{10942847,oh2024pilot,eskandari2025slicing}, they still face two main challenges.
First, the existing works mostly assume distributed precoding, where precoding computations are performed locally at each \ac{ORU}. Although this design reduces coordination complexity, it may lead to suboptimal \ac{UE} \ac{SE} and require more resources to satisfy \ac{UE} requirements. In contrast, \ac{ORAN} split options 8 and 7.1 defined by 3GPP enable centralized precoding and perform channel estimation in the O-Cloud, allowing the network to exploit global channel information from multiple \acp{ORU} \cite{3gpp_tr_38_816}. Centralized precoding therefore has great potential to improve cell-edge performance, achieve higher \ac{UE} \ac{SE}, and reduce unnecessary \ac{ORU} or antenna activation~\cite{topal2026unlockingenergysavingpotentialoran}.
To address this first challenge, this work considers both split options and captures how the placement of processing functions affects \ac{ETE} power consumption \cite{3gpp_tr_38_816,earl2026}.
Second, these methods usually require solving complex optimization problems for each network configuration, leading to relatively long online inference time and limiting their applicability to near-real-time control and deployment. Machine learning, particularly \ac{RL}, provides a promising alternative for solving dynamic resource-control problems, as it can learn a reusable policy through interaction with the environment and enable fast online decisions after training.

Following this idea, \ac{RL} has been applied to resource control in cell-free massive \ac{MIMO}. Several works \cite{9745785,10587306,10477038,10419708} formulate downlink power control, \ac{AP} selection, and cluster formation as \ac{DRL} problems to reduce computational complexity and improve energy efficiency. In \cite{9745785}, a \ac{DDPG} algorithm learns continuous downlink power-control policies and achieves near-optimal performance with much lower online complexity than conventional optimization algorithms. In \cite{10587306}, a hybrid-action \ac{DRL} framework jointly optimizes discrete \ac{AP} selection and continuous power-control coefficients. In \cite{10477038}, \ac{DRL} is used for joint \ac{AP} deployment and network-centric cluster formation to improve long-term energy efficiency. In \cite{10419708}, cooperative clustering and downlink power control are formulated jointly as \iac{DRL} problem, where the agent selects AP-centric clusters and allocates power. These studies focus only on power control, \ac{AP} selection and deployment, and cluster formation, and some consider single-antenna \acp{AP} \cite{9745785,10587306}, where antenna-level activation does not arise. For practical multi-antenna \ac{AP} deployments, dynamic antenna-level activation is an essential degree of freedom for energy-efficient operation.

This need is addressed in \cite{earl2026}, which studies energy-aware antenna and \ac{ORU} control with \ac{RL} under centralized precoding. However, two limitations remain. First, the \ac{RL} agent only controls the incremental change in the number of active antennas at each \ac{ORU} and does not optimize the \ac{ORU}--\ac{UE} association: each \ac{UE} is assumed to be served by all active \acp{ORU}. This simplifies the control problem but may associate \acp{UE} with \acp{ORU} having weak channels, wasting fronthaul and processing resources for a negligible \ac{SE} gain. Second, the policy is not scalable: it is tied to a fixed network configuration. Any change in the number of \acp{ORU} or \acp{UE} changes the state and action dimensions, so a new policy has to be trained for each configuration. \ac{RL} thus shifts the per-configuration effort from online inference to offline training, which remains costly in training time and energy.

The first limitation can be removed by extending the action space with the user-centric cluster formation. The scalability limitation, however, has a structural cause: policies that take fixed-size vectors as input, such as \acp{MLP}, cannot be reused when the network size changes. Transformers remove this constraint because they process a set of tokens of arbitrary length and use self-attention to capture the dependencies among entities \cite{vaswani2017attention}. Together with padding and masking, a single model can therefore handle different numbers of \acp{ORU} and \acp{UE}. Transformers have recently been applied to power control in cell-free massive \ac{MIMO}. In \cite{10994230}, a transformer predicts uplink and downlink powers for max-min fairness from \ac{UE} and \ac{AP} locations and adapts to varying numbers of \acp{UE} and \acp{AP} without retraining. In \cite{11306259}, a pilot-contamination-aware transformer for downlink power control uses pilot allocation information and attention-based masking. However, these works address power control only and do not consider antenna activation, user association, or the power consumed by radio, fronthaul, and cloud processing. To the best of our knowledge, transformers have not yet been combined with \ac{RL} for the energy-aware orchestration of these resources.

To close these gaps, we propose \ac{EACTRL}, which combines a transformer encoder with \ac{RL} to jointly control the number of active antennas at each \ac{ORU} and the user-centric cluster formation, so that a single trained model can be deployed across network configurations. The main contributions of this work are summarized below:
\begin{itemize}
\item We formulate the \ac{ETE} power minimization problem for cell-free massive \ac{MIMO} under \ac{ORAN} functional splits 7.1 and 8, accounting for radio, fronthaul, and cloud power subject to \ac{SE} requirements.
\item We propose \ac{EACTRL}, a transformer-based \ac{RL} algorithm that jointly controls the active antenna number at each \ac{ORU} and the user-centric cluster formation while ensuring \ac{QOS} for \acp{UE}. Padded and masked \ac{ORU}, \ac{UE}, and global tokens let one model serve different numbers of \acp{ORU} and \acp{UE}, and a transformer-based supervised learning refinement stage further reduces power without the high inference cost of greedy refinement.
\item We compare \ac{EACTRL} with several benchmark algorithms and schemes. The results show that \ac{EACTRL} offers the best overall trade-off among training time, training energy, online inference latency, \ac{ETE} power reduction, and \ac{UE} satisfaction rate for near-real-time resource orchestration.
\end{itemize}

\section{System Model and Problem Formulation}
\label{sec:system_model}

\begin{figure}[!t]
    \centering
    \includegraphics[width=0.4\columnwidth]{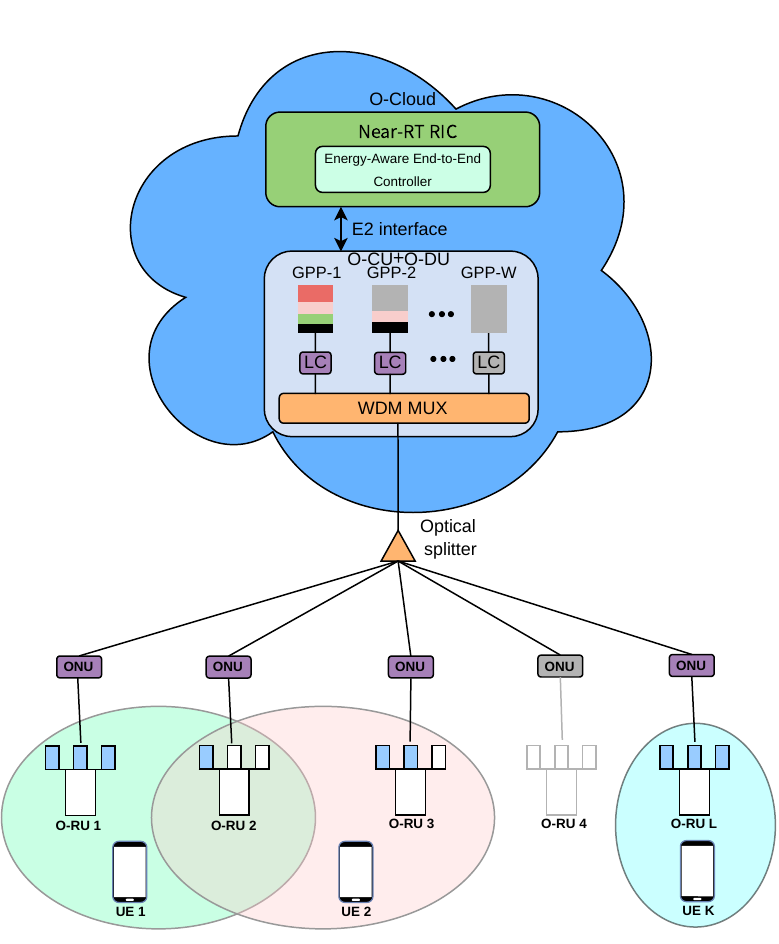}
    \caption{Cell-free massive MIMO architecture with centralized O-Cloud processing and optical fronthaul. O-RUs without active antennas (e.g., O-RU~4) are switched off together with their ONUs.}
    \label{figsys}
\end{figure}

We consider the downlink of \iac{ORAN} cell-free massive \ac{MIMO} network
illustrated in Fig.~\ref{figsys}. The system consists of $L$ \acp{ORU} connected
to a centralized O-Cloud through lossless optical fronthaul links, where virtualization
and shared processing resources enable centralized coordination
\cite{ref10}. Each \ac{ORU} is equipped with $N$ antenna elements and serves a
subset of $K$ single-antenna \acp{UE}. The system operates in \ac{TDD} mode using \ac{OFDM}, and both
channel estimation and downlink precoding are performed centrally at the
O-Cloud.
Let $\mathbf{h}_{kl}\in\mathbb{C}^{N}$ denote the channel between \ac{UE} $k$
and \ac{ORU} $l$. Under correlated Rayleigh fading, the channel is represented as $ \mathbf{h}_{kl} \sim\mathcal{N}_{\mathbb{C}} \left(\mathbf{0}, \mathbf{R}_{kl}\right)$,
where $\mathbf{R}_{kl}\in\mathbb{C}^{N\times N}$ is the spatial channel
covariance matrix. The corresponding average large-scale channel gain is
\(
    \beta_{kl}
    =
    \frac{1}{N}
    \mathbb{E}
    \left\{
        \left\|
            \mathbf{h}_{kl}
        \right\|^2
    \right\}.
\)
Each coherence block contains $\tau_c$ channel uses, of which $\tau_p$
are reserved for uplink pilot transmission and
$\tau_d=\tau_c-\tau_p$ are available for downlink data transmission.
\Ac{MMSE} channel estimation is applied at the O-Cloud, yielding the channel
estimate $\hat{\mathbf{h}}_{kl}$ and estimation error
$\tilde{\mathbf{h}}_{kl}
=
\mathbf{h}_{kl}
-
\hat{\mathbf{h}}_{kl}$, with estimation-error covariance
\(
    \mathbf{C}_{kl}
    =
    \mathbb{E}
    \left\{
        \tilde{\mathbf{h}}_{kl}
        \tilde{\mathbf{h}}_{kl}^{\mathrm{H}}
    \right\}
    \in\mathbb{C}^{N\times N},
\)
following the standard \ac{MMSE} estimation framework in
\cite[Chapter~4]{cell-free-book}.
The large-scale channel gains are used by the resource-control policy,
whereas the estimated small-scale channels are used for centralized
precoding.
\vspace{-2mm}
\subsection{Joint Antenna and Clustering Configuration}
\label{sec:joint_configuration}

The proposed controller jointly determines the number of active antenna
elements at each \ac{ORU} and the serving O-RU-UE association. The active number of antennas for all \acp{ORU}  can be represented by
\begin{equation}
    \mathbf{n}
    =
    \left[
        n_1,\ldots,n_L
    \right]^{\mathrm{T}},
    \qquad
    n_l\in\{0,1,\ldots,N\},
    \label{eq:antenna_configuration}
\end{equation}
where $n_l$ denotes the number of active antenna elements at \ac{ORU} $l$, and \ac{ORU} $l$ is considered inactive when $n_l=0$.

The association of \acp{ORU} and \acp{UE} can be collected in a matrix form,
\begin{equation}
    \mathbf{A}
    =
    [\alpha_{kl}]^{\mathrm{T}}
    \in
    \{0,1\}^{L\times K},
    \label{eq:association_matrix}
\end{equation}
where $\alpha_{kl}=1$ indicates that \ac{ORU} $l$ participates in serving
\ac{UE} $k$, while $\alpha_{kl}=0$ otherwise, so that $[\mathbf{A}]_{l,k}=\alpha_{kl}$ (row $l$ corresponds to \ac{ORU} $l$ and column $k$ to \ac{UE} $k$, consistent with $\boldsymbol{\Phi}[l,k]$). Accordingly, the serving cluster
of \ac{UE} $k$ is
\begin{equation}
    \mathcal{M}_k
    =
    \left\{
        l\in\{1,\ldots,L\}
        \,\middle|\,
        \alpha_{kl}=1
    \right\}.
    \label{eq:cluster_def}
\end{equation}
Thus, the cluster size of \ac{UE} $k$ is given by $|\mathcal{M}_k|$.

For a given $n_l$, the active antenna configuration at \ac{ORU} $l$ is represented by the diagonal mask
\begin{equation}
    \mathbf{B}_{l}(n_l)
    =
    \operatorname{diag}
    \left(
        \mathbb{I}\{1\leq n_l\},
        \ldots,
        \mathbb{I}\{N\leq n_l\}
    \right)
    \in
    \{0,1\}^{N\times N},
    \label{eq:antenna_mask}
\end{equation}
where $\mathbb{I}\{\cdot\}$ denotes the indicator function, which equals
1 when the condition inside the braces is satisfied and 0 otherwise.
The antenna and clustering decisions can jointly be represented for
\ac{UE} $k$ by
\begin{equation}
    \mathbf{Q}_{k}
    =
    \operatorname{diag}
    \left(
        \alpha_{k1}\mathbf{B}_{1}(n_1),
        \ldots,
        \alpha_{kL}\mathbf{B}_{L}(n_L)
    \right)
    \in
    \{0,1\}^{LN\times LN}.
    \label{eq:joint_selection_matrix}
\end{equation}
Each diagonal block
$\alpha_{kl}\mathbf{B}_{l}(n_l)\in\{0,1\}^{N\times N}$ corresponds to
one \ac{ORU}.
\subsection{Downlink Data Transmission}
\label{sec:downlink}
We consider centralized precoding since the channel estimation, precoding, and higher functions are implemented at the O-Cloud, as in   \cite{earl2026}. Let
$\mathbf{v}_k\in\mathbb{C}^{LN}$ denote the normalized precoding vector
for \ac{UE} $k$, where $\mathbb{E}\{\|\mathbf{v}_k\|^2\} = 1 $. The precoding vectors of all \acp{UE} are collected as
\(
    \mathbf{V}
    =
    \left[
        \mathbf{v}_1,\ldots,\mathbf{v}_K
    \right]
    \in\mathbb{C}^{LN\times K}.
    \label{eq:precoding_matrix}
\)
The downlink information symbols are represented by
$\boldsymbol{\varsigma}
=
[\varsigma_1,\ldots,\varsigma_K]^{\mathrm{T}}
\in\mathbb{C}^{K}$ and are assumed to be mutually independent with
unit average power, i.e.,
$\mathbb{E}\{\boldsymbol{\varsigma}
\boldsymbol{\varsigma}^{\mathrm{H}}\}
=
\mathbf{I}_K$.
Let $\rho_k$ denote the downlink transmit power allocated to \ac{UE} $k$, and
define the power allocation matrix as
\(
    \boldsymbol{\Lambda}
    =
    \operatorname{diag}
    \left(
        \sqrt{\rho_1},
        \ldots,
        \sqrt{\rho_K}
    \right).
    \label{eq:power_scaling}
\)
The received signals of all \acp{UE} can be written as
\begin{equation}
    \mathbf{y}
    =
    \mathbf{H}^{\mathrm{H}}
    \mathbf{V}
    \boldsymbol{\Lambda}
    \boldsymbol{\varsigma}
    +
    \boldsymbol{\varrho}
    \in\mathbb{C}^{K},
    \label{eq:network_receive}
\end{equation}
where
$\mathbf{H}=[\mathbf{h}_1,\ldots,\mathbf{h}_K]\in\mathbb{C}^{LN\times K}$
collects the network-wide channel vectors of all \acp{UE}, with
$\mathbf{h}_k=[\mathbf{h}_{k1}^{\mathrm{T}},\ldots,
\mathbf{h}_{kL}^{\mathrm{T}}]^{\mathrm{T}}$.
$\boldsymbol{\varrho}
\sim
\mathcal{N}_{\mathbb{C}}
(\mathbf{0},\sigma^2\mathbf{I}_K)$
is the receiver \ac{AWGN} vector, where $\sigma^2$ denotes the common receiver-noise variance assumed for all \acp{UE}.

Since user-centric clustering is adopted, the precoder of \ac{UE} $k$ is
obtained using \ac{PMMSE} processing
\cite{cell-free-book}. For this purpose, we define the set of \acp{UE} that
share at least one serving \ac{ORU} with \ac{UE} $k$ as
\begin{equation}
    \mathcal{K}_k
    =
    \left\{
        i\in\{1,\ldots,K\}
        \,\middle|\,
        \mathcal{M}_i\cap\mathcal{M}_k\neq\emptyset
    \right\}.
    \label{eq:relevant_users}
\end{equation}
Let $p_i$ denote the uplink pilot power of \ac{UE} $i$. For a given resource
configuration $(\mathbf{n},\mathbf{A})$, the \ac{PMMSE} system matrix for
\ac{UE} $k$ is
\begin{equation}
    \mathbf{G}_k(\mathbf{n},\mathbf{A})
    =
    \sigma^2\mathbf{I}_{LN}
    +
    \sum_{i\in\mathcal{K}_k}
    p_i
    \mathbf{Q}_k
    \left(
        \hat{\mathbf{h}}_i
        \hat{\mathbf{h}}_i^{\mathrm{H}}
        +
        \mathbf{C}_i
    \right)
    \mathbf{Q}_k ,
    \label{eq:pmmse_system}
\end{equation}
where $\hat{\mathbf{h}}_i = [\hat{\mathbf{h}}^{\mathrm{T}}_{i1}, \ldots, \hat{\mathbf{h}}^{\mathrm{T}}_{iL}]^{\mathrm{T}}$.
Instead of explicitly computing a matrix inverse, the unnormalized
\ac{PMMSE} precoding vector $\mathbf{u}_k\in\mathbb{C}^{LN}$ is given by
\begin{equation}
    \mathbf{u}_k
    =
    p_k
    \mathbf{G}_k^{-1}(\mathbf{n},\mathbf{A})
    \mathbf{Q}_k
    \hat{\mathbf{h}}_k .
    \label{eq:pmmse_linear_system}
\end{equation}
The corresponding normalized precoding vector is
\begin{equation}
    \mathbf{v}_k
    =
    \frac{
        \mathbf{Q}_k\mathbf{u}_k
    }{
        \sqrt{
            \mathbb{E}
            \left\{
                \left\|
                    \mathbf{Q}_k\mathbf{u}_k
                \right\|^2
            \right\}
        }
    },
    \label{eq:normalized_pmmse}
\end{equation}
Hence, $\mathbf{v}_k$ determines the spatial precoding direction, while
$\rho_k$ separately determines the downlink transmit power allocated to
\ac{UE} $k$.
Following the achievable downlink \ac{SE} expression in
\cite[Theorem~6.1]{cell-free-book}, the \ac{SE} of \ac{UE} $k$ is
\begin{equation}
    \mathrm{SE}_k
    =
        \frac{\tau_d}{\tau_c}
    \log_2
    \left(
        1+\mathrm{SINR}_k
    \right)
    \quad
    \text{[bit/s/Hz]},
    \label{eq:SE_dl}
\end{equation}
where the effective downlink \ac{SINR} is
\begin{equation}
    \mathrm{SINR}_k
    =
    \frac{
        \rho_k
        \left|
            \mathbb{E}
            \left\{
                \mathbf{h}_k^{\mathrm{H}}
                \mathbf{v}_k
            \right\}
        \right|^2
    }{
        \displaystyle
        \sum_{i=1}^{K}
        \rho_i
        \mathbb{E}
        \left\{
            \left|
                \mathbf{h}_k^{\mathrm{H}}
                \mathbf{v}_i
            \right|^2
        \right\}
        -
        \rho_k
        \left|
            \mathbb{E}
            \left\{
                \mathbf{h}_k^{\mathrm{H}}
                \mathbf{v}_k
            \right\}
        \right|^2
        +
        \sigma^2
    }.
    \label{eq:SINR_dl}
\end{equation}

Let
\(
    \mathcal{D}_{l}
    =
    \left\{
        i\in\{1,\ldots,K\}
        \,\middle|\,
        \alpha_{il}=1
    \right\}
    \label{eq:served_ue_set}
\)
denote the set of \acp{UE} served by \ac{ORU} $l$.
To characterize how the normalized precoder of \ac{UE} $k$ is distributed
among its serving \acp{ORU}, we partition
\(
    \mathbf{v}_k
    =
    \left[
        \mathbf{v}_{k1}^{\mathrm{T}},
        \ldots,
        \mathbf{v}_{kL}^{\mathrm{T}}
    \right]^{\mathrm{T}}.
    \label{eq:precoder_blocks}
\)
Since $\mathbf{v}_k$ already incorporates $\mathbf{Q}_k$,
$\mathbf{v}_{kl}=\mathbf{0}_N$ when \ac{ORU} $l$ does not serve \ac{UE} $k$.
We define
\begin{equation}
    \omega_k
    =
    \max_{l\in\mathcal{M}_k}
    \mathbb{E}
    \left\{
        \left\|
            \mathbf{v}_{kl}
        \right\|^2
    \right\},
    \label{eq:omega_k}
\end{equation}
which represents the largest fraction of the normalized precoder energy
associated with one serving \ac{ORU}.
The downlink powers are determined using the fractional
power-allocation rule in \cite[Eq.~(7.43)]{cell-free-book}:
\begin{equation}
    \rho_k
    =
    \rho_{\max}
    \frac{
        \left(
            \sum_{l\in\mathcal{M}_k}
            \beta_{kl}
        \right)^{\upsilon}
        \omega_k^{-\kappa}
    }{
        \displaystyle
        \max_{l\in\mathcal{M}_k}
        \sum_{i\in\mathcal{D}_{l}}
        \left(
            \sum_{j\in\mathcal{M}_i}
            \beta_{ij}
        \right)^{\upsilon}
        \omega_i^{1-\kappa}
    },
    \label{eq:power_allocation}
\end{equation}
where $\rho_{\max}$ is the maximum allowed transmit power per \ac{ORU},
$\upsilon\in[-1,1]$, and $\kappa\in[0,1]$ are adjustable parameters
that determine the relative emphasis placed on user fairness and system throughput.
\subsection{E2E Power Consumption Model}
\label{sec:power_model}

The joint antenna and clustering decisions affect the power consumption of multiple parts of the network. Changing the antenna configuration,
$\mathbf{n}$, modifies the digital front-end power consumption, which also impacts the physical layer processing such as precoding and \ac{DFT} \footnote{Since DFT is implemented after the precoding, for each active RF chain, separate DFT processing is implemented.}. Setting $n_l=0$ means that \ac{ORU} can be entirely switched off, which in this work, we assume that it will also switch off \ac{ONU} as well as any processing that was planned to be done for that \ac{ORU}. Changing the association matrix $\mathbf{A}$ alters
the set of \acp{ORU} participating in the transmission to each \ac{UE}, which also has an impact on precoding, coding, and mapping operations.  Therefore, both control variables affect the radio, processing, and optical-fronthaul
power consumption \cite{ozlem_jsac}. Backhaul and core-network power are not considered since their contributions are assumed to be small compared with the radio and processing components \cite{milano}. The number of active \acp{ORU} is defined as
\begin{equation}
    L_{\mathrm{on}}
    =
    \sum_{l=1}^{L}
    \mathbb{I}\{n_l>0\}.
    \label{eq:active_orus}
\end{equation}
Using the normalized precoder blocks defined in
Section~\ref{sec:downlink}, the transmit power of \ac{ORU} $l$ is
\begin{equation}
    P^{\mathrm{tx}}_l
    =
    \sum_{k\in\mathcal{D}_l}
    \rho_k
    \mathbb{E}
    \left\{
        \left\|
            \mathbf{v}_{kl}
        \right\|^2
    \right\},
    \qquad
    P^{\mathrm{tx}}_l
    \leq
    \rho_{\max}, \, \forall l\in{1,\ldots, L}.
    \label{eq:oru_tx_power}
\end{equation}

The total power associated with active \ac{RF} chains and radio transmission
across all \acp{ORU} is then expressed as
\begin{equation}
    P_{\mathrm{radio}}
    =
    \sum_{l=1}^{L}
    \left(
        n_l P_{\mathrm{st}}
        +
        \Delta^{\mathrm{tr}} P^{\mathrm{tx}}_l
    \right),
    \label{eq:radio_power}
\end{equation}
where $P_{\mathrm{st}}$ denotes the static power consumption of one active
\ac{RF} chain and $\Delta^{\mathrm{tr}}\geq1$ is the slope of the
load-dependent transmit-power component.

Let
$P_{\mathrm{RU,proc}}$ denote the aggregate processing power of all \acp{ORU},
$P_{\mathrm{cloud}}$ the centralized O-Cloud processing power, and
$P_{\mathrm{fh}}$ the total optical-fronthaul power. The \ac{ETE} network
power is then expressed as
\begin{equation}
    P_{\mathrm{tot}}
    =
    P_{\mathrm{radio}}
    +
    P_{\mathrm{RU,proc}}
    +
    P_{\mathrm{cloud}}
    +
    P_{\mathrm{fh}}.
    \label{eq:ptot}
\end{equation}
The processing and fronthaul terms depend on the selected functional split
and on the computational workload generated by the current antenna and
clustering configuration. Their calculation is described through the \ac{GOPS}
model below.

\subsection{GOPS Analysis}
\label{sec:gops_analysis}

The computational workload is evaluated in \ac{GOPS} and subsequently mapped to processing power. The workload
expressions of the considered \ac{PHY} operations are summarized in
Table~\ref{tab:GOPS_table} taken from \cite{ozlem_jsac}.
Under Option~8, all \ac{PHY} processing considered in the model is performed
at the O-Cloud side. Under Option~7.1, filtering, \ac{DFT}/IDFT, and resource mapping
are executed at the \ac{ORU} side, while the remaining higher-PHY operations are
processed at the O-Cloud side.
\begin{table}[tb]
    \centering
    \caption{GOPS formulations for various operations.}
    \vspace{-2mm}
    \begin{tabular}{l|l|l|l|l}
    Function & GOPS per unit* & Factor & 8 & 7.1 \\ \hline
    $C_{\mathrm{filter}, l}$ & ${40 f_s}/{10^9}$ & $n_l$ & \multirow{7}{*}{O-Cloud} &  \\
    $C_{\mathrm{DFT}, l}$ & $\frac{8 N_{\mathrm{DFT}} \log_2(N_{\mathrm{DFT}})}{T_s10^9}$ & $n_l$ &  & O-RU \\
    $C_{\mathrm{map},l}$ & $1.3 \mathrm{W}_r \mathrm{SE}^{1.5}_r$ & $\sum_{i=1}^K \alpha_{il}$ &  &  \\
    \cline{5-5}
    $C_{\mathrm{prec}, l}$ & $\left(\frac{8 \tau_d N_{\mathrm{used}}}{T_s 10^9 \tau_c} \right)$ & $n_l \sum_{i=1}^K \alpha_{il}$ &  &  \\
    $C_{\mathrm{mod},l}$ & $1.3 \mathrm{W}_r$ & $n_l$ &  & O-Cloud \\
    $C_{\mathrm{cod},l}$ & $5.2 \mathrm{W}_r \mathrm{SE}_r$ & $\sum_{i=1}^K \alpha_{il}$ &  &  \\
    $C_{\mathrm{netw},l}$ & $8 \mathrm{W}_r \mathrm{SE}_r$ & $1$  &  &  \\
    \hline
    \end{tabular}

    \footnotesize{  \vspace{2mm} *Total GOPS calculated by multiplying GOPS per unit and unit factor.}

    \label{tab:GOPS_table}
    \vspace{-8mm}
\end{table}
Here, $f_s$ denotes the sampling rate, $T_s$ is the \ac{OFDM} symbol duration,
$N_{\mathrm{DFT}}$ is the \ac{DFT} size, and $N_{\mathrm{used}}$ is the number
of used subcarriers. The normalized factors $W_r$ and $\mathrm{SE}_r$
scale the computational workload relative to the reference configuration
in \cite{ozlem_jsac}, which uses a bandwidth of $20$\,MHz and \iac{SE} of
$6$\,bit/s/Hz.

Let $C_{\mathrm{RU},l}$ denote the total \ac{GOPS} workload of the operations
assigned to \ac{ORU} $l$ according to Table~\ref{tab:GOPS_table}. The aggregate
O-RU-side processing power is modeled as
\begin{equation}
    P_{\mathrm{RU,proc}}
    =
    \frac{1}{\sigma^{\mathrm{RU}}_{\mathrm{c}}}
    \left(
        \mathcal{X} L_{\mathrm{on}} P^{\mathrm{proc}}_{\mathrm{RU},0}
        +
        \frac{\Delta_r}{C_{\mathrm{RU,max}}}
        \sum_{l=1}^{L} C_{\mathrm{RU},l}
    \right),
    \label{eq:ru_processing_power}
\end{equation}
where $\mathcal{X}=1$ for Option~7.1 and $\mathcal{X}=0$ for Option~8,
$P^{\mathrm{proc}}_{\mathrm{RU},0}$ denotes the idle processing-power
component, $C_{\mathrm{RU,max}}$ is the \ac{ORU} processing capacity,
$\Delta_r$ denotes the slope of the load-dependent processing power component, and
$\sigma^{\mathrm{RU}}_{\mathrm{c}}$ denotes the O-RU-side cooling
efficiency.

Similarly, let $C_{\mathrm{Cloud}}$ denote the aggregate \ac{GOPS} workload of
the operations assigned to the O-Cloud. The corresponding O-Cloud power is
\begin{equation}
    P_{\mathrm{cloud}}
    =
    P_{\mathrm{fixed}}
    +
    \frac{P_{\mathrm{idle,cloud}}}
    {\sigma^{\mathrm{Cloud}}_{\mathrm{c}}}
    +
    \frac{\Delta_c}
    {\sigma^{\mathrm{Cloud}}_{\mathrm{c}}
     C_{\mathrm{Cloud,max}}}
    C_{\mathrm{Cloud}},
    \label{eq:cloud_power}
\end{equation}
where $P_{\mathrm{fixed}}$ is the load-independent cloud infrastructure
power, $P_{\mathrm{idle,cloud}}$ is the idle processing-power component,
$C_{\mathrm{Cloud,max}}$ is the available cloud processing capacity,
$\Delta_c$ is the slope of the load-dependent part, and
$\sigma^{\mathrm{Cloud}}_{\mathrm{c}}$ denotes the data-center cooling
efficiency.

The total optical-fronthaul power accounts for both the O-RU-side optical
interfaces and the cloud-side transport equipment:
\begin{equation}
    P_{\mathrm{fh}}
    =
    P_{\mathrm{opt}}
    L_{\mathrm{on}}
    +
    \frac{\xi_{\mathrm{fh}}}
    {\sigma^{\mathrm{Cloud}}_{\mathrm{c}}}
    C_{\mathrm{fh}},
    \label{eq:fronthaul_power}
\end{equation}
where $P_{\mathrm{opt}}$ denotes the optical-transceiver power associated
with one active \ac{ORU}, and $\xi_{\mathrm{fh}}$ maps the cloud-side
fronthaul-load proxy $C_{\mathrm{fh}}$ to power consumption
\cite{ozlem_jsac}. Under the pooled-processing implementation,
the number of active optical line cards scales with the required cloud
processing resources \cite{topal2026}. Therefore, $C_{\mathrm{fh}}$ uses
the same numerical GOPS-based workload expression as
$C_{\mathrm{Cloud}}$.
\vspace{-1mm}
\subsection{E2E Power Minimization Problem}
\label{sec:optimization_problem}

The \ac{ETE} power consumption $P_{\mathrm{tot}}$ in
\eqref{eq:ptot} is jointly influenced by the antenna configuration
$\mathbf{n}$ and the O-RU--UE association matrix $\mathbf{A}$.
Changing $\mathbf{n}$ affects the number of active \ac{RF} chains and the
activation status of the \acp{ORU}, whereas changing $\mathbf{A}$ modifies
the serving relationships and the associated precoding, processing, and
fronthaul workloads. Accordingly, the joint resource-control problem is
formulated as
\begin{subequations} \label{eq:power_min_opt0:problem}
\begin{align}
 & \underset{\{\vect{n,\mathbf{A}}\}}{\text{minimize}} \quad P_{\text{tot}} \label{eq:power_min_opt0:objective} \\
     & \textrm{subject to} \nonumber \\ &\operatorname{SINR}_k\geq \gamma_k^{\mathrm{th}}, \quad \forall k \label{eq:power_min_opt0:SINR_constraint} \\
& n_l \in \{0,\ldots, N\}, \quad \forall l \label{eqc}\\
& \alpha_{kl} \le \mathbb{I}\{n_l>0\},\quad \forall l,k \label{eq:prob_e}\\
& \alpha_{kl} \in \{0,1\}, \quad \forall l,k
\label{eq:power_min_opt0:integer} .
\end{align}
\end{subequations}
The objective in \eqref{eq:power_min_opt0:objective} minimizes the
\ac{ETE} network power consumption.
Constraint \eqref{eq:power_min_opt0:SINR_constraint} guarantees that the
effective \ac{SINR} of each \ac{UE} satisfies the required threshold $\gamma_k^{\mathrm{th}}$. Since $\mathrm{SE}_k$ is a monotonically increasing function of $\mathrm{SINR}_k$, this is equivalent to requiring $\mathrm{SE}_k\ge\Gamma^{\min}$, the \ac{SE} target used in Section~\ref{sec3}, with $\gamma_k^{\mathrm{th}}=2^{\Gamma^{\min}\tau_c/\tau_d}-1$.
Constraint \eqref{eqc} restricts the number of active antennas at each
\ac{ORU} to an integer between zero and the deployed number $N$.
Constraint \eqref{eq:prob_e} ensures that an inactive \ac{ORU} cannot serve
any \ac{UE}, while \eqref{eq:power_min_opt0:integer} requires that the association variables are binary.
This is a constrained weighted group sparsity problem and is non-convex and combinatorial since both $\mathbf{n}$ and $\mathbf{A}$ contain discrete decision variables, also known to be NP-hard \cite{6855687}.   Moreover, the effective \ac{SINR} does not have a closed-form formulation with centralized precoding. In \cite{topal2026unlockingenergysavingpotentialoran}, an efficient solution has been developed by relaxations, and only optimizing $\mathbf{n}$. Although it provides strong performance as compared in Section \ref{sec:numerical_results}, the proposed algorithm is not feasible due to high complexity and unscalability. Therefore, in the next section, we reformulate this problem within a transformer-based \ac{RL} framework.

\section{Transformer-Based RL for Resource Orchestration}
\label{sec3}
To solve the resource-orchestration task in \eqref{eq:power_min_opt0:problem} as a sequential decision-making problem, we propose \ac{EACTRL}. Building upon the \ac{RL} formulation of \cite{earl2026}, \ac{EACTRL} retains the incremental antenna-control mechanism and the SE-aware reward components, while extending the decision space to jointly optimize per-O-RU antenna activation and per-UE serving-cluster sizes. By interacting with the environment, \ac{EACTRL} learns a policy for near-real-time resource orchestration, which can be deployed as an energy-saving xApp in the \ac{NRTRIC} in the O-Cloud.
\subsection{Sequential Decision-Making Formulation}
The joint antenna and clustering control problem is formulated as a sequential decision-making process.
Given the state information ${s}_t$ at decision step~$t$, the agent selects a joint control action $\boldsymbol{a}_t$ to adjust the number of active antennas at the \acp{ORU} and the serving-cluster sizes of the \acp{UE}. After the action is applied, the environment updates the network configuration, recomputes the \ac{UE} \ac{SE}, the SE-violation rate, which is the fraction of \acp{UE} whose \ac{SE} falls below \ac{SE} threshold and the corresponding network power consumption, and returns the reward $r_t$ together with the next state ${s}_{t+1}$. The state space, action space and reward function are specified below.

\textbf{State space:}
The large-scale channel gains between the \acp{ORU} and \acp{UE} are represented by $\boldsymbol{\Phi}\!\in\!\mathbb{R}^{L\times K}$, with $\boldsymbol{\Phi}[l,k]=\beta_{lk}$ corresponding to the channel gain between \ac{ORU} $l$ and \ac{UE} $k$. At decision step~$t$, the agent observes the state
\[
s_t = \big[\, \mathrm{vec}(\boldsymbol{\Phi}),\, \mathbf{n}_t,\, \mathrm{vec}(\mathbf{A}(t)),\, \frac{P_{\mathrm{tot}}}{P^{\mathrm{max}}_{\mathrm{tot}}},\, R_{\mathrm{vio}}(t) \,\big],
\]
where $\mathbf{n}_t = [n_{1,t}, \ldots, n_{L,t}]$ represents the current number of active antenna elements at all \acp{ORU}, $\mathbf{A}(t)$ is the current O-RU--UE association matrix and $P_{\mathrm{tot}}$ is normalized by the Full-on power consumption of the system $P^{\mathrm{max}}_{\mathrm{tot}}$. $R_{\mathrm{vio}}(t)=\frac{1}{K}\sum_{k=1}^{K}\mathbb{I}\{\mathrm{SE}_k<\Gamma^{\min}\}$
measures the proportion of \acp{UE} whose achieved \ac{SE} falls below the required level $\Gamma^{\min}$.
By combining the channel information with the current antenna and clustering configurations, the state provides the agent with the information needed to select the control action $\boldsymbol{a}_{t}$.

\textbf{Action space:}
An incremental joint action vector $\boldsymbol{a}_t = [\boldsymbol{a}^{(n)}_t,\, \boldsymbol{a}^{(c)}_t] \in \{-1,0,+1\}^{L+K}$ is produced by the near-RT controller at decision step $t$, where $\boldsymbol{a}^{(n)}_t \in \{-1,0,+1\}^{L}$ controls the change of the number of active antennas elements at each \ac{ORU}, and $a^{(n)}_{l,t}$ denotes the antenna control action selected for \ac{ORU}~$l$ equipped with $N$ antennas in total. Similarly,  $\boldsymbol{a}^{(c)}_t \in \{-1,0,+1\}^{K}$ controls the change of the cluster size for each \ac{UE}, and $a^{(c)}_{k,t}$ denotes the selected cluster size control action for \ac{UE} $k$.
After obtaining the cluster size of \ac{UE} $k$ at step $t+1$, the controller selects $|\mathcal{M}_k(t+1)|$ \acp{ORU} with the strongest channel gains among the currently active \acp{ORU} to serve \ac{UE} $k$. If the number of active \acp{ORU} is smaller than $|\mathcal{M}_k(t+1)|$, all the active \acp{ORU} are assigned to serve \ac{UE} $k$, and no additional \acp{ORU} are activated.

\textbf{Reward function:}
The reward is designed to favor energy-efficient network configurations while discouraging \ac{SE} violations, frequent cluster changes, and invalid control decisions.
At decision step $t$, the reward is given by
\[
r_t
=
-\frac{P_{\mathrm{tot}}}{P^{\mathrm{max}}_{\mathrm{tot}}}
-\lambda_\iota R_{\mathrm{vio}}(t)
-\mu\mathcal{Q}_{\mathrm{reconf}}(t)
-\zeta_t,
\]
where the four terms account for normalized \ac{ETE} power consumption, \ac{SE} violations, cluster reconfiguration, and infeasible actions, respectively.
The coefficient $\lambda_\iota$ is a rollout-dependent Lagrange multiplier that adjusts the penalty assigned to \ac{SE} violations.
After the $\iota$-th \ac{PPO} rollout, it is updated according to
$\lambda_{\iota+1}=\max(0,\,\lambda_\iota+\eta(\bar{R}_{\mathrm{vio}}^{(\iota)}-R^\ast))$,
where $\eta>0$ is the update step size,
$\bar{R}_{\mathrm{vio}}^{(\iota)}$ denotes the mean SE-violation rate over all \acp{UE} and decision steps collected in rollout $\iota$, and $R^\ast$ is the target SE-violation rate.
Consequently, the penalty becomes stronger when the observed SE-violation rate exceeds the target and is relaxed otherwise.
The coefficient $\mu>0$ determines the importance assigned to changes in the \ac{UE} serving sets.
Following \cite{10625071}, the reconfiguration cost is measured as the proportion of \acp{UE} whose serving clusters differ from those at the previous decision step:
\begin{equation}\label{eq:Qreconf}
\mathcal{Q}_{\mathrm{reconf}}(t)
=
\frac{1}{K}
\sum_{k=1}^{K}
\mathbb{I}
\{\mathcal{M}_k(t)\neq\mathcal{M}_k(t-1)\}.
\end{equation}
Invalid control decisions are handled through $\zeta_t$.
A complete \ac{ORU} shutdown incurs a penalty of $1.0$, while each additional invalid action contributes $0.05$ to $\zeta_t$.
These penalties discourage the policy from repeatedly visiting infeasible configurations during training.
Overall, the reward guides the policy toward antenna and clustering configurations with lower resource usage while maintaining the \ac{SE} requirement in \eqref{eq:power_min_opt0:SINR_constraint} and limiting serving-cluster reconfiguration to train a more stable policy.
\subsection{Transformer-Based EACTRL Architecture}
\begin{figure*}[!t]
    \centering
    \includegraphics[width=\textwidth,trim=0 5pt 0 5pt,clip]{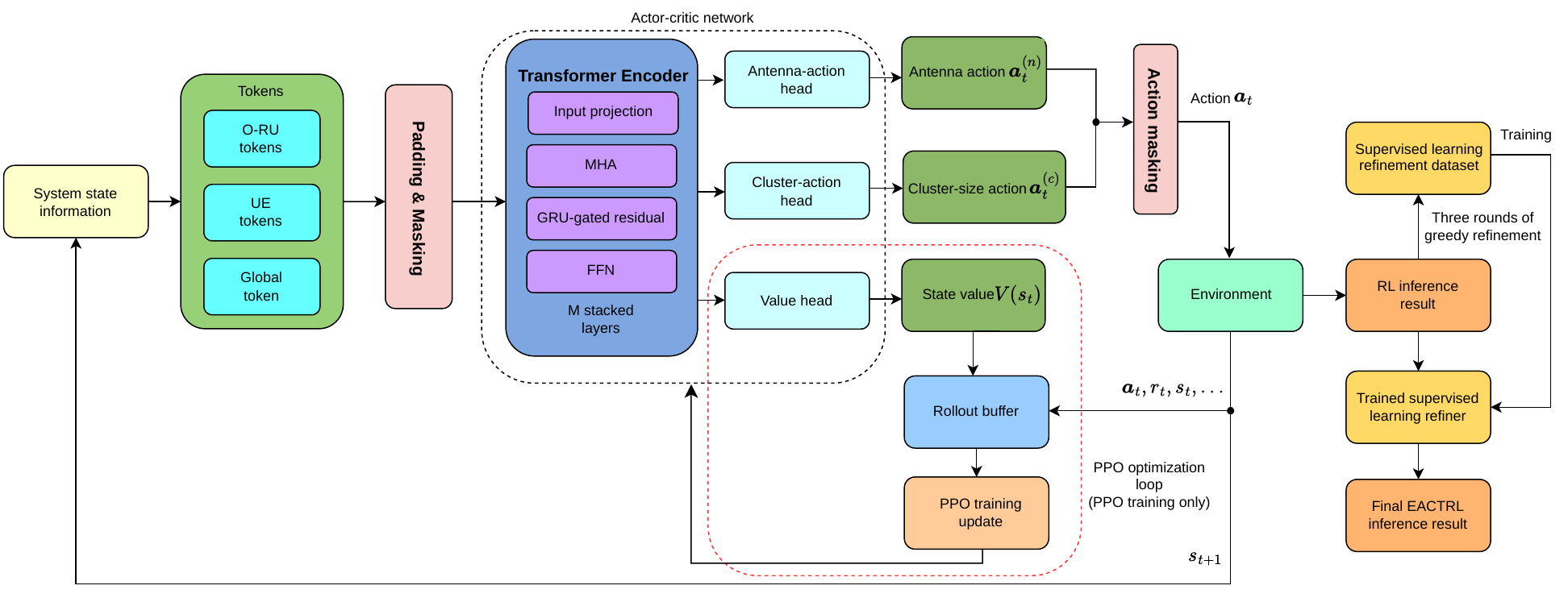}
    \caption{Architecture of the proposed EACTRL framework. A transformer-based actor--critic network is trained with PPO for joint antenna and clustering control; at inference, a supervised-learning (SL) refiner, trained to imitate greedy antenna pruning, further refines the RL result.}
    \label{fig:eactrl_architecture}
\end{figure*}

The overall architecture of the proposed \ac{EACTRL} algorithm, a transformer-based actor-critic network trained with \ac{PPO}, is illustrated in Fig.~\ref{fig:eactrl_architecture}.

\subsubsection{Token Design} Unlike MLP-based architectures that usually take a flattened state vector as input, a transformer requires its input to be represented as a sequence of tokens because the self-attention mechanism operates by modeling the relationships among individual input elements. In common semantic-understanding tasks of \acp{LLM}, tokens are words decomposed from a complete sentence, while in wireless network resource allocation, the tokens should be designed according to the structure of the network state, such as O-RU-level features, UE-level features, and global system-level features.
Specifically, the state space is divided into three types of tokens. The \ac{ORU} token for \ac{ORU} \(l\) is defined as
\(\mathbf{x}^{\mathrm{O-RU}}_l =
\left[
\frac{n_l}{N},
\mathbb{I}(n_l>0),
\mathbf{A}(t)_{l,:},
\boldsymbol{\Phi}_{l,:}
\right]\),
where \(n_l/N\) represents the normalized number of active antennas at \ac{ORU} \(l\), \(\mathbb{I}(n_l>0)\) indicates whether \ac{ORU} \(l\) is active, \(\mathbf{A}(t)_{l,:}\) is the \(l\)-th row of the association matrix \(\mathbf{A}(t)\), which denotes the association relationship between \ac{ORU} \(l\) and all \acp{UE}, and \(\boldsymbol{\Phi}_{l,:}\) is the \(l\)-th row of the channel gain matrix \(\boldsymbol{\Phi}\), which contains the channel gains from \ac{ORU} \(l\) to all \acp{UE}. The \ac{UE} token for \ac{UE} \(k\) is defined as
\(\mathbf{x}^{\mathrm{UE}}_k =
\left[
\mathbf{A}(t)_{:,k},
\boldsymbol{\Phi}_{:,k}
\right],\)
where \(\mathbf{A}(t)_{:,k}\) is the \(k\)-th column of the association matrix \(\mathbf{A}(t)\), which represents the serving relationship between all \acp{ORU} and \ac{UE} \(k\), and \(\boldsymbol{\Phi}_{:,k}\) is the \(k\)-th column of the channel gain matrix \(\boldsymbol{\Phi}\), which contains the channel gains from all \acp{ORU} to \ac{UE} \(k\). Moreover, the global token is defined as
\(
\mathbf{x}^{\mathrm{G}} =
\left[
\frac{P_{\mathrm{tot}}}{P^{\mathrm{max}}_{\mathrm{tot}}}, R_{\mathrm{vio}}(t),
\frac{L}{L_{\max}}, \frac{K}{K_{\max}}
\right],
\)
which captures the system-level power consumption, the SE-violation rate, and the normalized network size, so that the policy can distinguish different network sizes ($L_{\max}$ and $K_{\max}$ are defined below).
\subsubsection{Handling Different Network Configurations via Masking and Padding}
To accommodate varying numbers of \acp{ORU} and \acp{UE}, padding is employed to maintain fixed input dimensions, while masking is applied to distinguish valid tokens from padded ones, ensuring that the transformer processes only the information from active network entities. Let \(L_{\max}\) and \(K_{\max}\) denote the maximum numbers of \acp{ORU} and \acp{UE} considered during training. For a network configuration with \(L\leq L_{\max}\) \acp{ORU} and \(K\leq K_{\max}\) \acp{UE}, the channel gain matrix, association matrix, and antenna activation vector are padded to fixed dimensions:
\(
\boldsymbol{\Phi}^{\mathrm{pad}} \in \mathbb{R}^{L_{\max}\times K_{\max}},
\quad
\mathbf{A}^{\mathrm{pad}}(t) \in \mathbb{R}^{L_{\max}\times K_{\max}},
\quad
\mathbf{n}^{\mathrm{pad}}_t \in \mathbb{R}^{L_{\max}}.
\)
Entries corresponding to existing \acp{ORU} and \acp{UE} retain their original values, whereas the padded entries are filled with zeros.
To distinguish valid \acp{ORU} and \acp{UE} from padded positions, \ac{EACTRL} introduces \iac{ORU} mask and \iac{UE} mask:
\(
\mathbf{m}^{\mathrm{O-RU}}\in\{0,1\}^{L_{\max}},
\quad
\mathbf{m}^{\mathrm{UE}}\in\{0,1\}^{K_{\max}}.
\)
Here, \(m_l^{\mathrm{O-RU}}=1\) indicates that \ac{ORU} \(l\) is a valid \ac{ORU}, while \(m_l^{\mathrm{O-RU}}=0\) indicates a padded \ac{ORU}. Similarly, \(m_k^{\mathrm{UE}}=1\) represents a valid \ac{UE}, while \(m_k^{\mathrm{UE}}=0\) represents a padded \ac{UE}. Based on the padded state representation, \ac{EACTRL} constructs \(L_{\max}\) \ac{ORU} tokens, \(K_{\max}\) \ac{UE} tokens, and one global token, so it uses a fixed-length token sequence with \(L_{\max}+K_{\max}+1\) tokens.

The masks are also used in the output layer. The actor produces action logits for $L_{\max}$ \acp{ORU} and $K_{\max}$ \acp{UE}, but the actions corresponding to padded \acp{ORU} and \acp{UE} are masked and set to the no-operation action ($0$). In addition, invalid actions for valid \acp{ORU} and \acp{UE} are masked according to the system constraints, such as preventing the number of active antennas $n_l$ from becoming negative or exceeding $N$, and preventing the cluster size from exceeding the number of valid \acp{ORU}. In this way, \ac{EACTRL} decouples the policy input and output dimensions from the actual numbers of \acp{ORU} and \acp{UE}, enabling one trained policy to operate over multiple network configurations.
\subsubsection{Transformer-Based Actor-Critic Network}
The proposed model architecture contains a transformer-based actor-critic network, which captures the relationship between \ac{ORU}, \ac{UE} and global features.
Below, we describe the transformer-based actor-critic network through the three processing stages: token embedding, GTrXL-based feature
interaction, and output layer.
\paragraph{Token Embedding}
The padded state is represented by three token tensors:
$\mathbf{X}^{\mathrm{O-RU}}
\in\mathbb{R}^{B\times L_{\max}\times(2K_{\max}+2)}$,
$\mathbf{X}^{\mathrm{UE}}
\in\mathbb{R}^{B\times K_{\max}\times2L_{\max}}$,
and
$\mathbf{X}^{\mathrm{G}}
\in\mathbb{R}^{B\times1\times4}$,
where $B$ denotes the batch size.
Since these three types of raw tokens have different feature dimensions ($2K_{\max}+2$, $2L_{\max}$, and $4$, respectively), \ac{EACTRL} uses separate learnable projection layers to map them into the same \(d_{\mathrm{model}}\)-dimensional embedding space\cite{vaswani2017attention}, \cite{LIN2022111}:
\begin{subequations}\label{eq:input_projection}
\begin{align}
&\mathbf{H}^{\mathrm{O-RU}}
=
\mathrm{ReLU}
\left(
\mathbf{X}^{\mathrm{O-RU}}\mathbf{W}_{\mathrm{O-RU}}
+
\mathbf{b}_{\mathrm{O-RU}}
\right) \label{eq:input_projection_ap} \\[1mm]
&\mathbf{H}^{\mathrm{UE}}
=
\mathrm{ReLU}
\left(
\mathbf{X}^{\mathrm{UE}}\mathbf{W}_{\mathrm{UE}}
+
\mathbf{b}_{\mathrm{UE}}
\right) \label{eq:input_projection_ue} \\[1mm]
&\mathbf{H}^{\mathrm{G}}
=
\mathrm{ReLU}
\left(
\mathbf{X}^{\mathrm{G}}\mathbf{W}_{\mathrm{G}}
+
\mathbf{b}_{\mathrm{G}}
\right) \label{eq:input_projection_g}
\end{align}
\end{subequations}
where the rectified linear unit (ReLU)~\cite{9108717}
introduces nonlinearity into each projection.
The three projection layers have distinct trainable weight matrices
\(
\mathbf{W}_{\mathrm{O-RU}} \in \mathbb{R}^{(2K_{\max}+2)\times d_{\mathrm{model}}},
\quad
\mathbf{W}_{\mathrm{UE}} \in \mathbb{R}^{2L_{\max}\times d_{\mathrm{model}}},
\quad
\mathbf{W}_{\mathrm{G}} \in \mathbb{R}^{4\times d_{\mathrm{model}}},
\)
with corresponding trainable bias vectors
\(\mathbf{b}_{\mathrm{O-RU}}, \mathbf{b}_{\mathrm{UE}}, \mathbf{b}_{\mathrm{G}} \in \mathbb{R}^{d_{\mathrm{model}}}\).
After projection, the three types of tokens share a common embedding dimension, with
\(
\mathbf{H}^{\mathrm{O-RU}} \in \mathbb{R}^{B \times L_{\max} \times d_{\mathrm{model}}},
\quad
\mathbf{H}^{\mathrm{UE}} \in \mathbb{R}^{B \times K_{\max} \times d_{\mathrm{model}}},
\quad
\mathbf{H}^{\mathrm{G}} \in \mathbb{R}^{B \times 1 \times d_{\mathrm{model}}}.
\)
These embeddings are concatenated along the token dimension to form a unified sequence
\(
\mathbf{H}^{(0)}
=
\left[
\mathbf{H}^{\mathrm{O-RU}},
\quad
\mathbf{H}^{\mathrm{UE}},
\quad
\mathbf{H}^{\mathrm{G}}
\right],
\)
where
\(
\mathbf{H}^{(0)}
\in
\mathbb{R}^{B \times (L_{\max}+K_{\max}+1) \times d_{\mathrm{model}}}.
\)
This unified sequence serves as the input to the GTrXL-style transformer encoder.
\paragraph{GTrXL-Based Feature Interaction}
The embedded \ac{ORU}, \ac{UE}, and global tokens are jointly processed by
$M$ stacked GTrXL encoder layers. Each layer combines \ac{MHA}
with a position-wise \ac{FFN}, together with pre-layer
normalization and GRU-style gated residual connections for improved training
stability \cite{parisotto2020stabilizing}. Through the attention operation,
each token can incorporate information from other network entities according
to learned relevance weights. For a single attention head, the operation is
written as
\begin{equation}
\mathrm{Attention}
\left(
\mathbf{Q},
\mathbf{K},
\mathbf{V}
\right)
=
\mathrm{Softmax}
\left(
\frac{
\mathbf{Q}\mathbf{K}^{T}
}{
\sqrt{D_K}
}
\right)
\mathbf{V},
\end{equation}
following the standard scaled dot-product attention formulation
\cite{vaswani2017attention}, \cite{LIN2022111}.
For the $m$-th GTrXL layer, the query, key, and value matrices are obtained
from learnable projections of the normalized representation
$\mathbf{H}^{(m-1)}$, with \(\mathbf{H}^{(0)}\) being the embedded token sequence to be fed into the first encoder layer and $D_K$ denotes the key matrix dimension. The Softmax operation
normalizes the pairwise attention scores before they are applied to the
value vectors.

The position-wise transformation within each layer is
\begin{equation}
\mathrm{FFN}(\mathbf{h})
=
\mathrm{ReLU}
\left(
\mathbf{h}\mathbf{W}_{1}
+
\mathbf{b}_{1}
\right)
\mathbf{W}_{2}
+
\mathbf{b}_{2},
\end{equation}
where \(\mathbf h\) denotes the hidden representation of an individual token. Within each GTrXL layer, the same \ac{FFN} parameters \(\mathbf W_1,\mathbf W_2,\mathbf b_1,\mathbf b_2\) are independently applied to every token position.
The detailed GTrXL formulation, including \ac{MHA}, \ac{FFN}, pre-layer normalization, and GRU-style gated residual connections, follows \cite{parisotto2020stabilizing}.
\paragraph{Output Layer}
The output layer maps the encoded tokens obtained from the GTrXL-style transformer encoder to the actor and critic outputs required by \ac{PPO}. The encoder output is first divided into \ac{ORU}, \ac{UE}, and global representations:
\(
\mathbf{H}^{\mathrm{out}}
=
\left[
\mathbf{Z}^{\mathrm{O-RU}},
\mathbf{Z}^{\mathrm{UE}},
\mathbf{Z}^{\mathrm{G}}
\right],
\)
where
\(
\mathbf{Z}^{\mathrm{O-RU}}
=
\left[
\mathbf{z}^{\mathrm{O-RU}}_1,\ldots,\mathbf{z}^{\mathrm{O-RU}}_L
\right],
\mathbf{Z}^{\mathrm{UE}}
=
\left[
\mathbf{z}^{\mathrm{UE}}_1,\ldots,\mathbf{z}^{\mathrm{UE}}_K
\right].
\)
Here, \(\mathbf{z}^{\mathrm{O-RU}}_l\) denotes the encoded token of \ac{ORU} \(l\), \(\mathbf{z}^{\mathrm{UE}}_k\) denotes the encoded token of \ac{UE} \(k\), and \(\mathbf{Z}^{\mathrm{G}}\) is the encoded global token.

For the actor network, the encoded \ac{ORU} tokens are passed through the antenna-action head to generate the action probabilities for antenna activation:
\begin{equation}
\boldsymbol{\pi}^{(n)}_l
=
\mathrm{Softmax}
\left(
\mathbf{z}^{\mathrm{O-RU}}_l
\mathbf{W}_{n}
+
\mathbf{b}_{n}
\right),
\quad l=1,\ldots,L,
\end{equation}
where \(\boldsymbol{\pi}^{(n)}_l \in \mathbb{R}^{3}\) corresponds to the probabilities of decreasing, keeping, or increasing the number of active antennas at \ac{ORU} \(l\).
Similarly, the encoded \ac{UE} tokens are passed through the cluster-action head to generate the action probabilities for cluster-size control:
\begin{equation}
\boldsymbol{\pi}^{(c)}_k
=
\mathrm{Softmax}
\left(
\mathbf{z}^{\mathrm{UE}}_k
\mathbf{W}_{c}
+
\mathbf{b}_{c}
\right),
\quad k=1,\ldots,K,
\end{equation}
where \(\boldsymbol{\pi}^{(c)}_k \in \mathbb{R}^{3}\) represents the probabilities of decreasing, keeping, or increasing the serving cluster size of \ac{UE} \(k\). During training, the model randomly selects actions according to the probability distributions.
The two heads together give the joint action $\boldsymbol{a}_t$ defined in the action space above.

For the critic network, the encoded \ac{ORU} and \ac{UE} tokens are first aggregated as
\(
\bar{\mathbf{z}}^{\mathrm{O-RU}}
=
\frac{1}{L}
\sum_{l=1}^{L}
\mathbf{z}^{\mathrm{O-RU}}_l,
\quad
\bar{\mathbf{z}}^{\mathrm{UE}}
=
\frac{1}{K}
\sum_{k=1}^{K}
\mathbf{z}^{\mathrm{UE}}_k.
\)
Then, the state value is estimated by the value head:
\begin{equation}
V_{\theta}(s_t)
=
f_V
\left(
\left[
\mathbf{Z}^{\mathrm{G}},
\bar{\mathbf{z}}^{\mathrm{O-RU}},
\bar{\mathbf{z}}^{\mathrm{UE}}
\right]
\right),
\end{equation}
where \(f_V(\cdot)\) denotes a learnable value network.
\subsubsection{Transformer-Based Supervised Learning Refinement} To further improve \ac{EACTRL}'s performance on power consumption but without the high inference cost of greedy refinement \cite{earl2026}, we introduce a transformer-based supervised learning refinement stage. A student refiner is trained to imitate the antenna-reduction behavior of the greedy refinement using samples generated from the \ac{EACTRL} output configurations with three rounds of greedy refinement \cite{earl2026}. For each accepted greedy update step, the supervised learning target is defined as the residual antenna reduction
\begin{equation}
\Delta \mathbf{n^{\star}}=\mathbf{n^{\mathrm{before}}}-\mathbf{n^{\mathrm{after}}},
\end{equation}
and the dataset is written as
\begin{equation}
\mathcal{G}_{\mathrm{SL}}
=
\left\{
\left(s_i^{\mathrm{pad}}, \Delta \mathbf{n}_i^{\star}\right)
\right\}_{i=1}^{N_{\mathrm{SL}}},
\end{equation}
where \(s_i^{\mathrm{pad}}\) denotes the padded input state of the \(i\)-th supervised learning sample, and \(N_{\mathrm{SL}}\) is the total number of supervised learning samples in the dataset. The refiner uses the same size-adaptive transformer backbone as \ac{EACTRL}, but replaces the \ac{PPO} heads with an antenna-refinement head that predicts, for each valid \ac{ORU}, the number of antennas to remove:
\begin{equation}
\boldsymbol{\varpi}_l^{\mathrm{re}}=\mathrm{Softmax}(z_l^{\mathrm{O-RU}}\mathbf{W}_{r}+\mathbf{b}_{r}),
\end{equation}
where \(\boldsymbol{\varpi}_l^{\mathrm{re}}\) denotes the predicted probability distribution over the possible antenna-reduction values for \ac{ORU} \(l\), \(z_l^{\mathrm{O-RU}}\) is the encoded token of \ac{ORU}~$l$, obtained by encoding the padded state information of the next decision step, i.e., the original state information combined with the output action of \ac{EACTRL}. \(\mathbf{W}_{r}\) and \(\mathbf{b}_{r}\) are the trainable weight matrix and bias vector of the antenna-refinement head, respectively. During inference, the refiner applies a few lightweight antenna-reduction steps to the \ac{EACTRL} result, while padded \acp{ORU} are masked.

The complete \ac{EACTRL} inference procedure is summarized in Algorithm~\ref{alg:eactrl_inference_sl}. The trained policy is run for $T$ steps from two initializations, \texttt{open} (all antennas active and every \ac{UE} served by all \acp{ORU}) and \texttt{close} (all antennas inactive), and at each step the cluster-size actions are mapped to O-RU--UE associations as described in Section~\ref{sec3}-A. Among the two resulting configurations, the one with the lowest SE-violation rate is selected, with the lowest power consumption as tie-breaker. The supervised-learning refiner is then applied to the selected configuration, and each refinement step is accepted only if it does not increase the SE-violation rate.

In Algorithm~\ref{alg:eactrl_inference_sl}, $\Tokenize(\cdot)$ builds the padded \ac{ORU}, \ac{UE}, and global tokens together with the masks $\mathbf{m}^{\rm RU}$ and $\mathbf{m}^{\rm UE}$ from the current state, as described in Section~\ref{sec3}-B. $\TopORU(\boldsymbol{\Phi},\mathbf{n},|\mathcal{M}^{\rm tar}_k|)$ assigns to each \ac{UE} $k$ the $|\mathcal{M}^{\rm tar}_k|$ active \acp{ORU} with the strongest large-scale channel gains. $\Repair(\cdot)$ enforces consistency between the antenna configuration and the association matrix: \iac{ORU} that serves no \ac{UE} is switched off ($n_l=0$), and \iac{ORU} with $n_l=0$ is removed from all serving clusters; in the refinement stage it also rebuilds $\mathbf{A}$ for the updated antenna vector $\mathbf{n}'$ under the current cluster-size constraint.

\begin{algorithm}[H]
\caption{EACTRL: Energy-Aware Control with Transformer-Based RL}
\label{alg:eactrl_inference_sl}
\fontsize{8}{9}\selectfont
\begin{algorithmic}[1]
\State \textbf{Input:} PPO policy $\pi_\theta$, refiner $f_\psi$,
environment $\mathcal{E}$
\Statex \hspace{\algorithmicindent}steps $T$,
$\boldsymbol{\Phi}$, $L_{\max}$, $K_{\max}$
\State $\mathcal{C}\gets\emptyset$

\For{mode $\in\{\texttt{close},\texttt{open}\}$}
    \State $s_0\gets\mathcal{E}.\texttt{reset}(\text{mode})$
    \State Extract $\mathbf{n}_0,\mathbf{A}_0$ from $s_0$;
    $\mathbf{n}\gets\mathbf{n}_0$, $\mathbf{A}\gets\mathbf{A}_0$

    \For{$t=1$ to $T$}
        \State $(\tilde{s},\mathbf{m}^{\rm RU},\mathbf{m}^{\rm UE})
        \gets \Tokenize(\boldsymbol{\Phi},\mathbf{n},\mathbf{A})$
        \State $\boldsymbol{a}_t
        \gets \pi_\theta(\tilde{s},\mathbf{m}^{\rm RU},\mathbf{m}^{\rm UE})$
        \State Decode masked actions
        $\boldsymbol{a}^{(n)}_t,\boldsymbol{a}^{(c)}_t$
        \State $\mathbf{n}\gets
        \text{Clip}(\mathbf{n}+\Delta(\boldsymbol{a}^{(n)}_t),0,N)$
        \State $|\mathcal{M}^{\rm tar}_k|\gets
        \text{Clip}(\sum_l\alpha_{kl}+\Delta(\boldsymbol{a}^{(c)}_{k,t}),1,L)$
        \State $\mathbf{A}\gets
        \TopORU(\boldsymbol{\Phi},\mathbf{n},|\mathcal{M}^{\rm tar}_k|)$
        \State $(\mathbf{n},\mathbf{A})\gets\Repair(\boldsymbol{\Phi},\mathbf{n},\mathbf{A})$
        \State $(P_{\rm tot},R_{\rm vio})\gets
        \texttt{Simulate}(\mathbf{n},\mathbf{A})$
    \EndFor

    \State $\mathcal{C}\gets
    \mathcal{C}\cup\{(\mathbf{n},\mathbf{A},P_{\rm tot},R_{\rm vio})\}$
\EndFor

\State Select best $(\mathbf{n},\mathbf{A},P_{\rm tot},R_{\rm vio})$
from $\mathcal{C}$ (lowest $R_{\rm vio}$, then lowest $P_{\rm tot}$)
\State \Comment{Supervised learning refinement}
\While{$\sum_{l=1}^{L}n_l>0$}
    \State $(\tilde{s}^{\rm re},\mathbf{m}^{\rm RU},\mathbf{m}^{\rm UE})
    \gets \Tokenize(\boldsymbol{\Phi},\mathbf{n},\mathbf{A})$
    \State $\Delta\mathbf{n}^{\rm re}
    \gets f_\psi(\tilde{s}^{\rm re},\mathbf{m}^{\rm RU})$
    \If{$\|\Delta\mathbf{n}^{\rm re}\|_1=0$}
        \State \textbf{break}
    \EndIf
    \State $\mathbf{n}'\gets
    \text{Clip}(\mathbf{n}-\Delta\mathbf{n}^{\rm re},0,N)$
    \State $\mathbf{A}'\gets
    \Repair(\boldsymbol{\Phi},\mathbf{n}',\mathbf{A})$
    \State $(P'_{\rm tot},R'_{\rm vio})\gets
    \texttt{Simulate}(\mathbf{n}',\mathbf{A}')$
    \If{$R'_{\rm vio}>R_{\rm vio}$}
        \State \textbf{break}
    \Else
        \State $(\mathbf{n},\mathbf{A},P_{\rm tot},R_{\rm vio})
        \gets(\mathbf{n}',\mathbf{A}',P'_{\rm tot},R'_{\rm vio})$
    \EndIf
\EndWhile

\State \textbf{Output:} $\mathbf{n}^{\rm final}=\mathbf{n}$,
$\mathbf{A}^{\rm final}=\mathbf{A}$, $P_{\rm tot}$, $R_{\rm vio}$

\end{algorithmic}
\end{algorithm}

\section{Numerical Analysis}
\label{sec:numerical_results}
This section evaluates the performance of the proposed \ac{EACTRL} algorithm through numerical analysis. Both the network simulator and the \ac{RL} training framework are implemented in Python.

We consider a $1~\mathrm{km} \times 1~\mathrm{km}$ square region, where \acp{ORU} are deployed in a grid layout, and the O-Cloud is positioned at the center. Unless otherwise stated, the network consists of $L=16$ \acp{ORU}, each equipped with $N=8$ antenna elements. The access link operates at a carrier frequency of 3 GHz, and a minimum spectral efficiency of 2 bit/s/Hz is required for each \ac{UE}. \ac{UE} locations are randomly sampled from a uniform spatial distribution. The channel model and other system parameters are summarized in Table~\ref{tab:sim_and_hyper}, while the optical fronthaul and processing parameters follow \cite{ozlem_jsac}.
To account for variations in network conditions, we conduct 100 Monte Carlo simulations with predefined random seeds. The reported average power consumption is calculated only from the simulations in which all \acp{UE} satisfy their \ac{SE} requirements, whereas the satisfaction rate, which is defined as the percentage of Monte Carlo simulations in which all \acp{UE} satisfy their \ac{SE} requirements, is evaluated over all 100 Monte Carlo simulations. The \ac{PPO} hyperparameters used for \ac{EACTRL} training are also provided in Table~\ref{tab:sim_and_hyper}. During training, each episode begins with a newly generated network realization, where \ac{UE} positions and channel statistics are updated using a different random seed.
\subsection{Benchmark Algorithms}
We compare the proposed \ac{EACTRL} algorithm with the following benchmarks:
\begin{itemize}
\item \texttt{Full-on}: All \acp{ORU} and antennas are active, and every \ac{UE} is served by all \acp{ORU}.
\item \texttt{Heuristic}: The heuristic algorithm of \cite{earl2026} with the 90\%-gain association rule of \cite{11587903}.
\item \texttt{Full-greedy}: Starting from \texttt{Full-on}, the greedy refinement of \cite{earl2026} sequentially deactivates antennas at each \ac{ORU}, updating the serving clusters with the 90\%-gain rule. A reduction is accepted only if neither the number of \acp{UE} violating their \ac{SE} requirements nor the total power consumption increases.
\item \texttt{Lasso-based}: Algorithm~2 of \cite{topal2026unlockingenergysavingpotentialoran}, which imposes group-Lasso sparsity on the precoding variables, with the \ac{SE} constraints approximated by channel samples, and deactivates antennas with small activation variables.
\item \texttt{EACRL}\acused{EACRL}: Energy-aware control with \ac{RL}, an MLP-based \ac{PPO} counterpart of \ac{EACTRL} that is trained separately for each network configuration. It extends the \ac{EARL} algorithm of \cite{earl2026} with \ac{UE} clustering control.
\end{itemize}

\begin{table*}[t]
\centering
\caption{Simulation Parameters}
\label{tab:sim_and_hyper}
\vspace{-3mm}
\begin{tabular}{lclc}
\toprule
\multicolumn{4}{l}{\textit{System Configuration}} \\
\midrule
\textbf{Parameter} & \textbf{Value} & \textbf{Parameter} & \textbf{Value} \\
$\tau_c$, $\tau_p$ & 260, 6 & $N$ & 8  \\
$B_W$, $f_s$ & 100, 122.88\,MHz & ASD & $15^\circ$  \\
$N_{\mathrm{DFT}}$, $N_{\mathrm{used}}$ & 4096, 2667 & $T_s$ & 35.68\,$\mu$s   \\
  $p$, $\rho_{\text{max}}$ & 0.5, 5\,W &  ${\sigma^{\mathrm{Cloud}}_{\mathrm{c}}}$, ${\sigma^{\mathrm{RU}}_{\mathrm{c}}}$ & 0.9, 1  \\
  $(\upsilon,\kappa)$ & $(-0.5,\,0.5)$ & $\Delta^{\rm tr}$ & 4  \\
$P_{\mathrm{st}}$\rev{} & 6.8\,W per ant. & $\Delta_r$, $\Delta_c$ & 74\,W \\
$P_{\mathrm{idle}}$, $P_{\mathrm{fixed}}$ & 20.8\,W, 120\,W & $C_{\mathrm{RU,max}}$, $C_{\mathrm{Cloud,max}}$ & 180, 360\,GOPS \\
$P_{\mathrm{opt}}$, $P_{\mathrm{OLT}}$  & 1.8\,W, 20\,W & $\Delta_{\mathrm{ptp}}$ & 4.6 \\
\midrule
\multicolumn{4}{l}{\textit{PPO Training Hyperparameters}} \\
\midrule
Learn. rate & $10^{-4}$ & Discount fact. & 0.999 \\
GAE par. & 0.97 & Clip range $\epsilon$ & 0.2 \\
Batch size & 256 & $\eta$ & 0.05 \\
$\mathrm{Clu}_0$ & 3 & $\mu$ & 0.02 \\
\midrule
\multicolumn{4}{l}{\textit{Algorithm-Specific Hyperparameters (EACRL / EACTRL)}} \\
\midrule
Target KL & 0.025 / 2 & $\lambda_0$ & 0.3 / 3 \\
Netw. struct. (EACRL) & [256, 256, 256] & $L_{\max}$, $K_{\max}$ (EACTRL) & 36, 15 \\
$d_{\mathrm{model}}$ (EACTRL) & 128 & Attention heads & 4 \\
Encoder layers & 2 & FFN hidden dim & 256 \\
Dropout & 0.1 & Gate bias init & 2 \\
\bottomrule
\end{tabular}
\end{table*}

\subsection{Training Strategies and Training Power Consumption Analysis of Models}
\label{sec:training_power}
The training strategies of the two \ac{RL} algorithms are different because \ac{EACTRL} is designed to operate across multiple network configurations. For \ac{EACRL}, the number of \acp{ORU} $L$ and the number of \acp{UE} $K$ remain fixed throughout the entire training process. In contrast, a single \ac{EACTRL} model is trained on 12 combinations of $L$ and $K$, with $L \in \{9,16,25\}$, $K \in \{4,6,8,10\}$, and its resulting policy is expected to generalize to a broader range of network configurations, including combinations of $L$ and $K$ that are unseen during training. Initially, we evaluate the model across $56$ combinations of $L$ and $K$, with
$L\in\{9,16,25,36\}$, $K\in\{2,3,...,15\}$. Ultimately, we restrict the final testing range of the model to
$L\in\{16,25\}$, $K\in\{2,3,...,12\}$
comprising $22$ network configurations to preserve a good satisfaction rate and power consumption performance.

In order to more accurately analyze the power consumption reduction of the two \ac{RL} algorithms, we analyzed the power consumption of the \ac{RL} models during the training and inference stages. Based on the related experiments in \cite{10884953}, the power consumption of the inference stage can be considered negligible. The average power consumption throughout the entire training process of \ac{EACRL} and \ac{EACTRL} is $71.93$~W and $124.69$~W, respectively. The training for both algorithms is implemented on an NVIDIA H100 80 GB HBM3 GPU configured with a MIG 7g.80gb instance, which demonstrates that the power consumed during model training is substantially lower than the power savings achieved by deploying the \ac{RL} models.
\subsection{Runtime and Complexity Comparison of the Considered Algorithms}
\begin{table*}[t]
 \centering
 \caption{Comparison of computational complexity, online inference time, and offline training time of the considered algorithms ($L=16$, $K=4$, Split~8, 2~bit/s/Hz). Inference runs on a 4.5~GHz CPU and training on an NVIDIA H100 GPU.}
 \label{tab:runtime_comparison}
 \newcolumntype{C}{>{\centering\arraybackslash}X}
 \begin{tabularx}{\linewidth}{c|CCC}
 \toprule
 \textbf{Algorithm} & \textbf{Online Complexity} & \textbf{Avg. Online Inference Time (s)} & \textbf{Avg. Offline Training Time} \\
 \midrule
 \texttt{Full-on} & $\mathcal{O}(C_{\rm sim})$ & 0.60 & -- \\
 \texttt{Heuristic} & $\mathcal{O}(C_{\rm sim})$ & 0.05 & -- \\
 \texttt{Full-greedy} & $\mathcal{O}(N_{\rm FG}C_{\rm sim})$ & 2.67 & -- \\
 \texttt{Lasso-based} & $\mathcal{O}(C_{\rm opt}(L,K,N))$ & 300 & -- \\
 \texttt{EACRL} & $\mathcal{O}(2TC_{\rm fwd}^{\rm MLP}+4C_{\rm sim})$ & 0.42 & 2 h 40 min \\
 Proposed \texttt{EACTRL} & $\mathcal{O}(2TC_{\rm fwd}^{\rm Tr}+5C_{\rm sim})$ & 0.81 & 40.2 min \\
 \bottomrule
 \end{tabularx}
\end{table*}
As shown in  Table \ref{tab:runtime_comparison}, the six resource orchestration algorithms demonstrate different offline training and online inference times. Since the choice of functional split has a negligible impact on these times, we consider Split 8 with $K=4$ \acp{UE} and \ac{SE} requirement of $2$ bit/s/Hz for the comparison. Average online inference time is the key factor to determine whether an algorithm can be used for near-real-time control which is our goal in this paper and the \ac{ORAN} near-real-time control loop operates on a time scale between 10~ms and 1~s \cite{oran_arch}. Among the considered algorithms, only \ac{EACRL} ($0.42$~s) and \ac{EACTRL} ($0.81$~s) fall within this range, whereas Full-greedy ($2.67$~s) and Lasso-based ($300$~s) exceed it.

To further explain the inference times, Table~\ref{tab:runtime_comparison} also lists the online computational complexity of each algorithm. Let $C_{\rm sim}$ denote the cost of one physical-layer simulation for a given antenna vector $\mathbf n$ and association matrix $\mathbf{A}$. Full-on and Heuristic each need one simulation; Heuristic is faster in practice because it activates fewer antennas, uses a sparser association matrix, and has a negligible sorting cost. Full-greedy needs one simulation per antenna-deactivation trial, where $N_{\rm FG}\leq LN$ is the number of active antennas entering the greedy stage. For \ac{EACRL} and \ac{EACTRL}, $T$ is the number of inference steps in Algorithm~\ref{alg:eactrl_inference_sl}, which are run from both the \texttt{close} and \texttt{open} initializations, and $C_{\rm fwd}^{\rm MLP}$ and $C_{\rm fwd}^{\rm Tr}$ are the costs of one forward pass of the MLP-based and transformer-based \ac{PPO} policies. The accelerated inference evaluates only the last two candidates of each initialization, which gives four simulations; \ac{EACTRL} needs one more simulation to evaluate the refined result. The Lasso-based algorithm solves an optimization problem for each network instance at cost $C_{\rm opt}(L,K,N)$, which explains its much longer inference time.

As a result, Full-greedy and Lasso-based perform good in power consumption but they are not selectable due to the inference time constraint. In the other four algorithms, \ac{EACRL} and \ac{EACTRL} achieve much lower power consumption and \ac{EACTRL} is better because of its advantage in offline training time, and this is also a direct manifestation of \ac{EACTRL}'s scalability. It should be noted that 40.2 min is not the accurate model training time for \ac{EACTRL} in the case of $L = 16$, $K = 4$. Because in \ac{EACTRL} we train one model to handle 22 network configurations and 40.2 min is roughly calculated by dividing the training time of this model by 22. Overall, \ac{EACTRL} is the most suitable algorithm for near-real-time control in our simulation scenarios due to its short offline model training time and online inference time.
\subsection{RL vs Transformer-based RL: Scalability of EACTRL}
\begin{figure}[!t]
    \centering
    \includegraphics[width=\sfw]{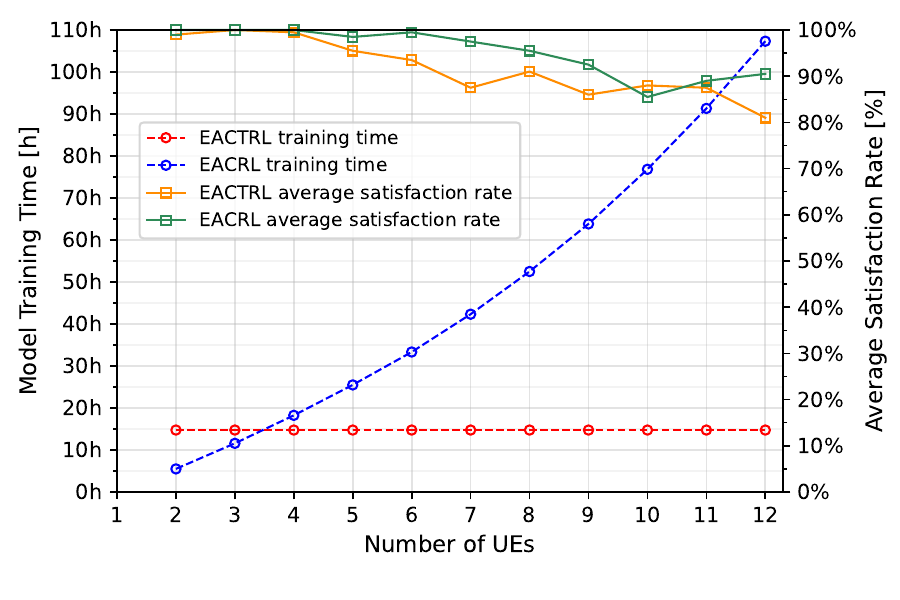}
    \caption{Training time (dashed, left axis) and average satisfaction rate (solid, right axis) versus the number of UEs. EACTRL is a single model covering all 22 configurations ($L\in\{16,25\}$), whereas the EACRL training time is cumulative over the separately trained models. The satisfaction rate is the percentage of Monte Carlo runs in which all UEs meet the SE requirement.}
    \label{figoutage1}
    \vspace{-2mm}
\end{figure}
To demonstrate the scalability of \ac{EACTRL}, we compare it with \ac{EACRL} in terms of the total training time and the satisfaction rate during inference (Fig.~\ref{figoutage1}). The dashed lines show the training time. \ac{EACTRL} requires training only one model, which covers all 22 network configurations ($L\in\{16,25\}$, $K\in\{2,3,\ldots,12\}$), so its training time remains constant at approximately 14 hours and 45 minutes. \ac{EACRL} requires one model per configuration, so its curve is the cumulative training time of the models up to the given $K$ and reaches the total of all 22 models at $K=12$. At $K=12$, the training time of \ac{EACTRL} is only $13.7\%$ of that of \ac{EACRL}, demonstrating the superior scalability of \ac{EACTRL}.
The solid lines in Fig.~\ref{figoutage1} represent the average satisfaction rate of every pair of configurations ($(16,K)$ and $(25,K)$). As the number of \acp{UE} increases, both algorithms' models show a decreasing trend in the satisfaction rate during inference, but the rates remain above $80\%$. In most cases, the satisfaction rate of \ac{EACTRL} is lower than that of \ac{EACRL} but within an acceptable range.
\subsection{Achieved Average SE vs SE Thresholds}
\begin{figure*}[!t]
    \centering
    \subfloat[]{\includegraphics[width=0.485\textwidth]{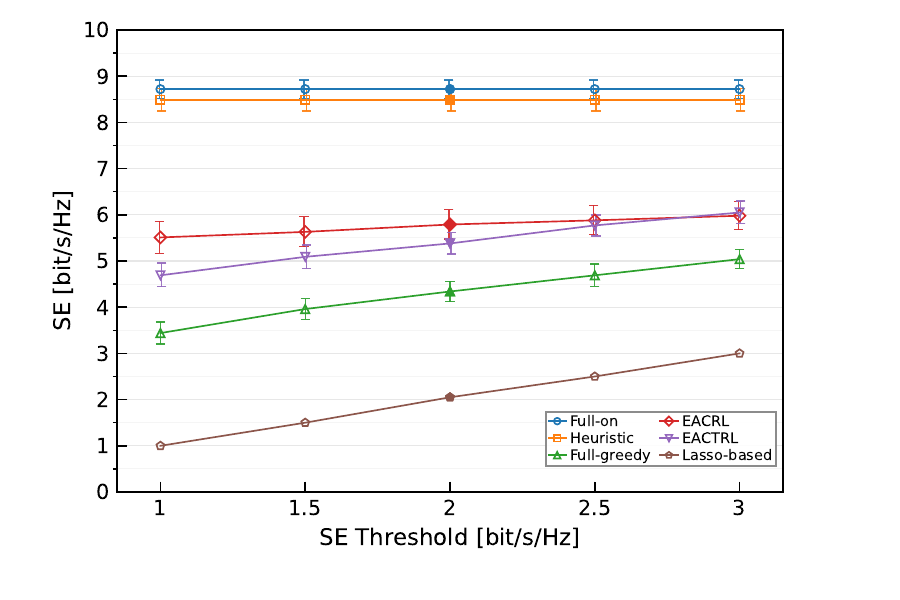}\label{figSEthreshold}}
    \hfil
    \subfloat[]{\includegraphics[width=0.485\textwidth]{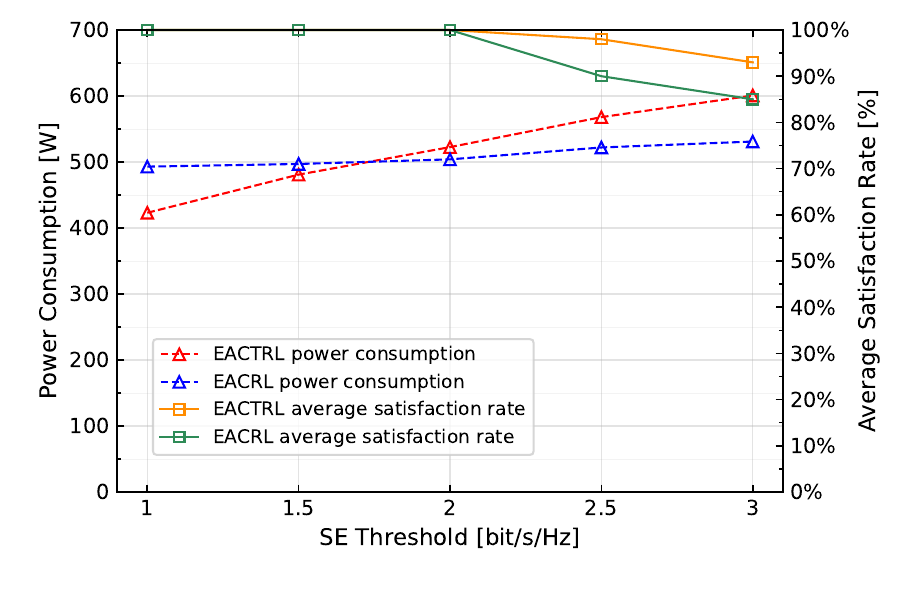}\label{figoutage2}}
    \caption{Impact of the SE threshold applied at inference ($L=16$, $K=4$, Split~8). (a) Achieved mean SE with 95\% confidence intervals; filled markers indicate the 2~bit/s/Hz threshold used for training the RL models. (b) E2E power consumption (dashed, left axis) and satisfaction rate (solid, right axis) of EACRL and EACTRL, both trained with a 2~bit/s/Hz threshold.}
    \label{fig:se_threshold_panels}
    \vspace{-2mm}
\end{figure*}
\begin{figure*}[!t]
    \centering
    \subfloat[]{\includegraphics[width=0.485\textwidth]{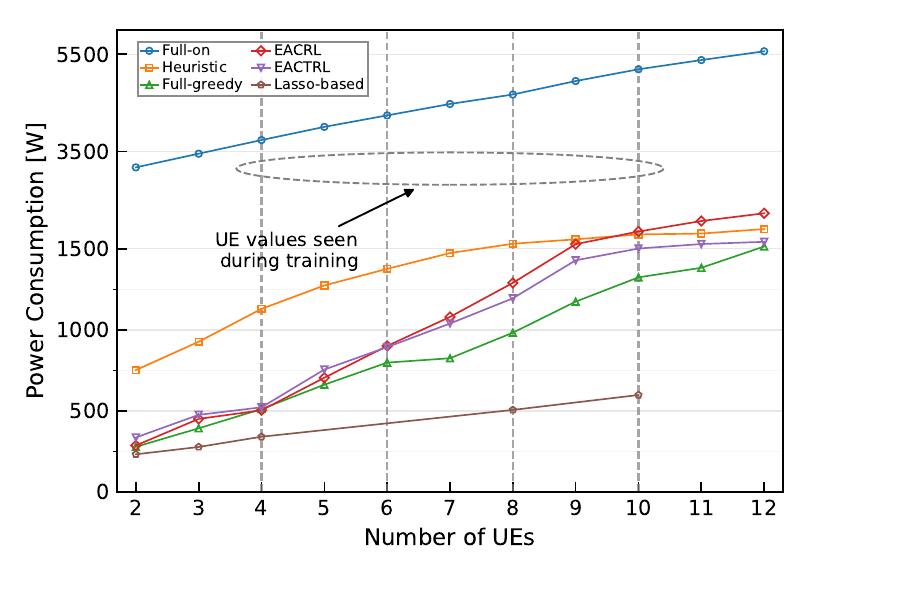}\label{figsplit1}}
    \hfil
    \subfloat[]{\includegraphics[width=0.485\textwidth]{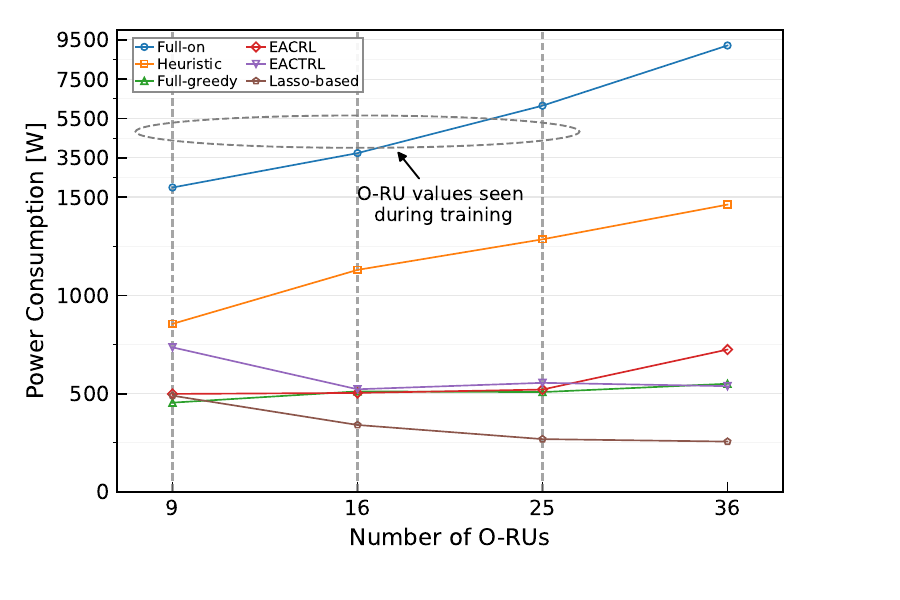}\label{figsplit2}}
    \caption{E2E power consumption of the considered algorithms vs. (a) the number of UEs ($L=16$), (b) the number of O-RUs ($K=4$). Vertical dashed lines mark the UE and O-RU numbers used for training EACTRL; the y-axis is compressed above 1500~W. In both figures, Split~8 is considered with a 2~bit/s/Hz SE target.}
    \label{fig:power_panels}
    \vspace{-2mm}
\end{figure*}
Fig.~\ref{figSEthreshold} compares the achieved average \ac{SE} and the corresponding 95\% confidence
intervals in inference among all the six resource orchestration algorithms under different \ac{SE} thresholds. The filled markers indicate the \ac{SE} threshold used during training, i.e., 2 bit/s/Hz. All the models are trained under the configuration of 16 \acp{ORU} and 4 \acp{UE} under split 8. Full-on and Heuristic maintain constant high \ac{SE} of 8.72 and 8.49 bit/s/Hz, respectively, across different \ac{SE} thresholds. This is expected since both algorithms maintain fixed resource configurations regardless of the \ac{SE} threshold applied during inference. Lasso-based achieves an average \ac{SE} that closely follows the \ac{SE} threshold applied during inference, with very narrow 95\% confidence intervals. \ac{EACRL}, \ac{EACTRL} and Full-greedy achieve \ac{SE} values substantially higher than the corresponding \ac{SE} thresholds. \ac{EACRL} generally achieves the highest average \ac{SE}, but exhibits relatively wide 95\% confidence intervals. In contrast, the \ac{SE} of \ac{EACTRL} increases from 4.69 to 6.05 bit/s/Hz as the \ac{SE} threshold increases from 1 to 3 bit/s/Hz, gradually closing the gap with \ac{EACRL} and slightly surpassing it at the highest threshold, while maintaining narrower confidence intervals. Full-greedy achieves the lowest average \ac{SE} among the three algorithms, but generally exhibits the narrowest confidence intervals. Overall, although the RL-based models are trained with \iac{SE} threshold of 2 bit/s/Hz, they maintain relatively high average \ac{SE} across different thresholds during inference, demonstrating their ability to generalize to \ac{SE} requirements beyond those encountered during training.

\subsection{E2E Power Consumption}
The achieved \ac{ETE} power consumption of our proposed \ac{EACTRL} algorithm and the baselines under different number of \acp{UE} and \acp{ORU} is shown in Fig.~\ref{figsplit1} and Fig.~\ref{figsplit2}, respectively. In Fig.~\ref{figsplit1}, the \ac{ORU} number is set to 16 and split~8 is considered. As the number of \acp{UE} increases, the power consumption of all the algorithms increases and Full-on and Lasso-based consistently exhibit the highest and lowest power consumption, respectively. The Heuristic algorithm exhibits substantially higher power consumption than the RL-based algorithms at low \ac{UE} counts, but the gap narrows as the number of \acp{UE} increases. Full-greedy achieves power consumption comparable to or slightly lower than that of the RL-based algorithms. The two RL-based algorithms achieve similar power consumption at low \ac{UE} counts, but \ac{EACTRL} increasingly outperforms \ac{EACRL} as the number of \acp{UE} grows, suggesting that a single \ac{EACTRL} model trained across configurations scales better to larger numbers of \acp{UE} than the separately trained \ac{EACRL}. In Fig.~\ref{figsplit2}, the \ac{UE} number is set to 4 and it also considers split~8. As the number of \acp{ORU} increases, different trends are observed in the algorithms. The power consumption of Full-on, Heuristic and \ac{EACRL} continuously increase, suggesting that these algorithms are less suitable for energy-efficient operation in networks with large number of \acp{ORU}. Full-greedy exhibits a gradual increase in power consumption, whereas \ac{EACTRL} does not increase with the number of \acp{ORU} and remains almost constant for $L\ge16$. At $L=9$, the smallest training value, \ac{EACRL} achieves lower power consumption than \ac{EACTRL}, so the advantage of \ac{EACTRL} appears for larger networks. At $L=36$, which is not used in training, \ac{EACTRL} achieves power savings comparable to those of Full-greedy. Taken together, these results demonstrate the competitive energy efficiency of \ac{EACTRL} across varying network sizes, with increasingly pronounced advantages over \ac{EACRL} at larger network sizes, and indicate its ability to generalize to unseen network configurations during training.

\subsection{Trade-off between Power Consumption and Rate Satisfaction Rate}
As shown in Fig.~\ref{figoutage2}, we compare the power consumption and average satisfaction rate of the two \ac{RL} algorithms under different \ac{SE} thresholds. As in Fig.~\ref{figSEthreshold}, we consider 16 \acp{ORU} and 4 \acp{UE}; the functional split and \ac{SE} threshold in training are also the same, which is split 8 and 2 bit/s/Hz. The solid lines demonstrate the average satisfaction rate of the two algorithms, which illustrate that both \ac{RL} algorithms maintain a 100\% satisfaction rate when the \ac{SE} threshold during inference is no higher than the training threshold of 2 bit/s/Hz. However, as the \ac{SE} threshold increases beyond 2 bit/s/Hz, the satisfaction rates of both algorithms gradually decrease, with \ac{EACRL} exhibiting a more pronounced decline than \ac{EACTRL}. The dashed lines show the power consumption of the two \ac{RL} algorithms, which increases with the \ac{SE} threshold for both algorithms. \ac{EACTRL} consumes less \ac{ETE} power than \ac{EACRL} when the \ac{SE} threshold is below 2 bit/s/Hz, whereas \ac{EACRL} achieves lower power consumption when the threshold is equal to or greater than 2 bit/s/Hz. Hence, above the training threshold, \ac{EACTRL} trades higher power consumption for higher satisfaction rates.
\subsection{The Impact of E2E Resource Orchestration on Power Consumption}
\begin{figure*}[!t]
    \centering
    \subfloat[]{\includegraphics[width=0.485\textwidth]{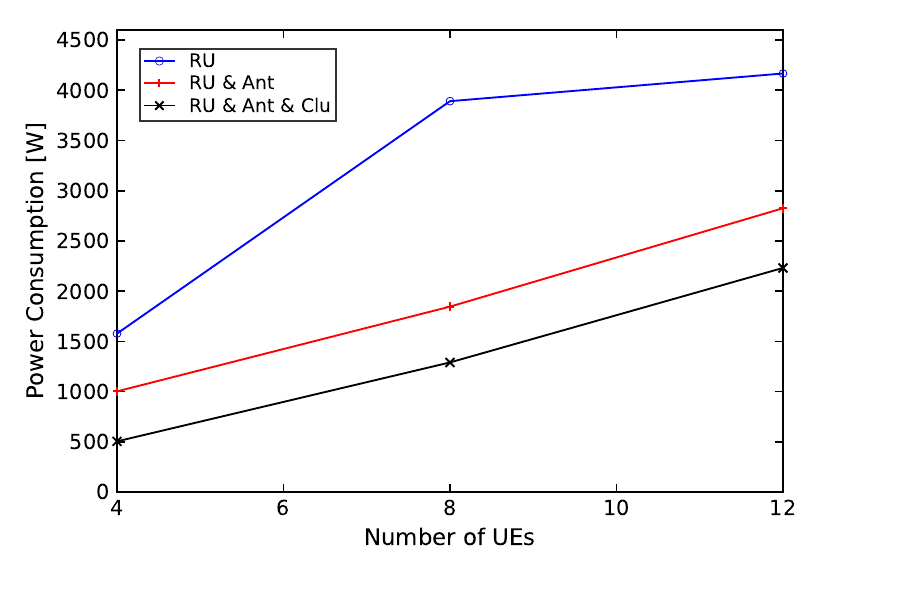}\label{fig:optical_fh_e2e_power}}
    \hfil
    \subfloat[]{\includegraphics[width=0.485\textwidth]{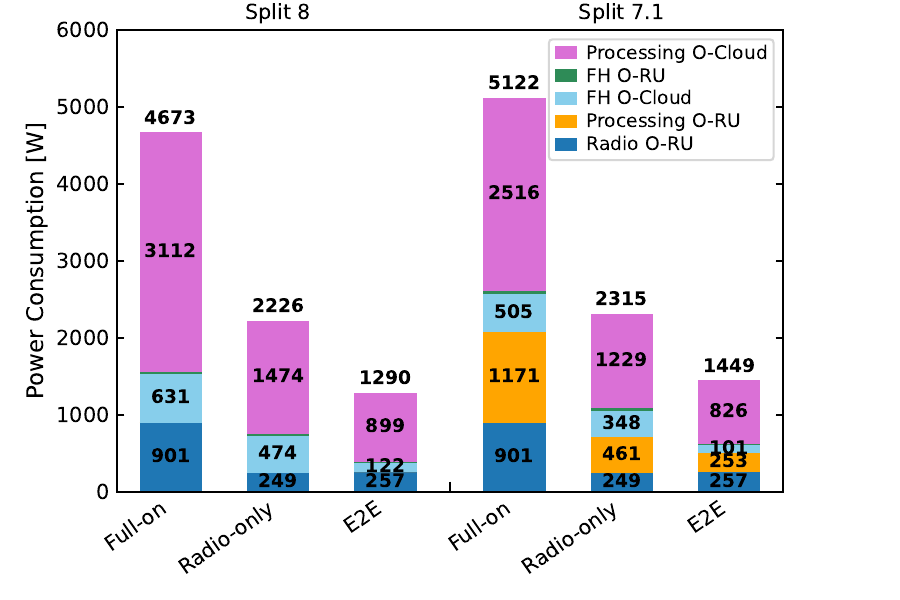}\label{fig:power_breakdown_split8_split71}}
    \caption{ (a) Different control granularities under Split~8: ``RU'' switches O-RUs on/off, ``RU \& Ant'' additionally sets the number of active antennas per O-RU, and ``RU \& Ant \& Clu'' also controls the user-centric clusters ($L=16$). (b) Power breakdown under Split~8 and Split~7.1 for Full-on, Radio-only, and joint E2E orchestration ($L=16$, $K=8$).}
    \label{fig:granularity_panels}
    \vspace{-2mm}
\end{figure*}
Fig.~\ref{fig:optical_fh_e2e_power} illustrates \ac{ETE} power consumption of different resource orchestration schemes.  We consider 16 \acp{ORU}, split 8 and 2 bit/s/Hz \ac{SE} threshold. In this experiment, we adopt \ac{EACRL} rather than \ac{EACTRL} to focus on the resource granularity rather than scalability. Since \ac{EACRL} is trained separately for each network configuration, it is more suitable for evaluating the performance under individual configurations. In Fig.~\ref{fig:optical_fh_e2e_power}, \ac{EACRL} corresponds to the "RU \& Ant \& Clu" scheme. For the other two benchmark algorithms, "RU \& Ant" is exactly the \ac{EARL} algorithm taken from \cite{earl2026}, while "RU" is derived from the original \ac{EARL} algorithm by removing antenna-level control and retaining only \ac{ORU} control. Specifically, all antennas of \iac{ORU} are activated when it is switched on. It is shown in Fig.~\ref{fig:optical_fh_e2e_power} that joint \ac{ORU}, antenna, and clustering control reduces \ac{ETE} power consumption by 68\%, 66.8\%, and 46.5\% compared with \ac{ORU} control alone for 4, 8, and 12 \acp{UE}, respectively. The additional savings from clustering control decrease from 49.7\% to 21.0\%, but increase in absolute terms from 497.91~W to 594.32~W. These \ac{ETE} power savings stem from finer-grained resource control: antenna-level control avoids unnecessary antenna activation, while clustering control provides additional flexibility in assigning serving \acp{ORU} to \acp{UE}.
Fig.~\ref{fig:power_breakdown_split8_split71} compares the \ac{ETE} power consumption breakdown of different schemes with RU \& Ant \& Clu joint control under split 8 and split 7.1. Similar to Fig.~\ref{fig:optical_fh_e2e_power}, 16 \acp{ORU} and 8 \acp{UE} are considered. The benchmark "Radio-only" is derived from the \ac{EACRL} algorithm, but only radio-side power is optimized, while cloud and fronthaul power consumption are not jointly coordinated. Full-on incurs high cloud processing power because all radio resources remain active, resulting in a large processing workload. Radio-only reduces unnecessary radio resource activation, which also indirectly reduces fronthaul and cloud processing demands. Compared with Radio-only, \ac{ETE} slightly increases radio power, but further reduces cloud processing power under the two splits.
This is because \ac{ETE} jointly accounts for radio, fronthaul, and cloud power consumption, allowing a slight increase in radio power to be offset by possible larger savings elsewhere in the network.
The results also show that split 8 achieves lower \ac{ETE} power consumption than split 7.1, as the additional \ac{ORU} processing power under split 7.1 outweighs its cloud processing savings. Overall, \ac{ETE} achieves a substantial reduction in the \ac{ETE} power consumption compared with Full-on and Radio-only, highlighting the importance of considering \ac{ETE} power consumption in communication resource orchestration problems.
\section{Conclusion}
\label{sec5}
In this work, we investigated the integration of Transformer with \ac{RL} for near-real-time control of terrestrial communication networks to minimize \ac{ETE} power consumption while satisfying the \ac{QOS} requirements of each \ac{UE}.
The proposed \ac{EACTRL} algorithm combines energy-aware joint antenna and clustering control with a Transformer architecture to support different network configurations. Beyond its ability to generalize to unseen configurations, \ac{EACTRL} requires 86.3\% less model training time than the \ac{EACRL} baseline when all 22 test configurations are covered. With 16 \acp{ORU}, 4 \acp{UE}, functional split 8, and \iac{SE} threshold of 2~bit/s/Hz, the \ac{ETE} power consumption reductions achieved by \ac{EACTRL} reach 86\% relative to Full-on and 53.7\% relative to Heuristic. Under this configuration, \ac{EACTRL} achieves a mean \ac{SE} of 5.38~bit/s/Hz and an average inference time of 0.81~s, supporting energy-efficient resource allocation within the \ac{ORAN}'s near-real-time limit. The present study has limitations. \ac{EACTRL} is trained on a bounded set of configurations ($L\in\{9,16,25\}$, $K\in\{4,6,8,10\}$) and evaluated for $L\in\{16,25\}$ and $K\in\{2,3,...,12\}$, its satisfaction rate is lower than that of the per-configuration \ac{EACRL} at higher loads, and the padded-token design fixes the maximum network size $L_{\max}$ and $K_{\max}$. The evaluation uses independent Monte Carlo snapshots, without user mobility or time-varying traffic, and does not include the delay and energy cost of switching \acp{ORU} and antennas. Future work includes extending \ac{EACTRL} to mobile users and dynamic traffic, accounting for the reconfiguration cost, removing the dependence on the maximum network size, and validating the approach on \iac{ORAN} testbed.
\bibliographystyle{IEEEtran}
\bibliography{IEEEabrv,refs}

\end{document}

%% file: acronyms.tex
\begin{acronym}
\acro{MIMO}[MIMO]{multiple-input multiple-output}
\acro{ORAN}[O-RAN]{Open Radio Access Network}
\acro{RL}[RL]{reinforcement learning}
\acro{DRL}[DRL]{deep reinforcement learning}
\acro{DDPG}[DDPG]{deep deterministic policy gradient}
\acro{PPO}[PPO]{proximal policy optimization}
\acro{RF}[RF]{radio frequency}
\acro{SE}[SE]{spectral efficiency}
\acro{SINR}[SINR]{signal-to-interference-plus-noise ratio}
\acro{ORU}[O-RU]{O-RAN radio unit}
\acro{UE}[UE]{user equipment}
\acro{ETE}[E2E]{end-to-end}
\acro{AP}[AP]{access point}
\acro{QOS}[QoS]{quality of service}
\acro{TDD}[TDD]{time-division duplex}
\acro{OFDM}[OFDM]{orthogonal frequency-division multiplexing}
\acro{MMSE}[MMSE]{minimum mean-squared error}
\acro{PMMSE}[P-MMSE]{partial minimum mean-squared error}
\acro{AWGN}[AWGN]{additive white Gaussian noise}
\acro{DFT}[DFT]{discrete Fourier transform}
\acro{GOPS}[GOPS]{giga operations per second}
\acro{MLP}[MLP]{multilayer perceptron}
\acro{SL}[SL]{supervised learning}
\acro{LLM}[LLM]{large language model}
\acro{MHA}[MHA]{multi-head attention}
\acro{FFN}[FFN]{feed-forward network}
\acro{ONU}[ONU]{optical network unit}
\acro{NRTRIC}[near-RT RIC]{near-real-time RAN intelligent controller}
\acro{PHY}[PHY]{physical layer}
\acro{EARL}[EARL]{Energy-Aware Adaptive Antenna Control with reinforcement learning}
\acro{EACRL}[EACRL]{energy-aware control with reinforcement learning}
\acro{EACTRL}[EACTRL]{energy-aware control with transformer-based reinforcement learning}
\acroindefinite{MIMO}{a}{a}
\acroindefinite{ORAN}{an}{an}
\acroindefinite{RL}{an}{a}
\acroindefinite{DRL}{a}{a}
\acroindefinite{DDPG}{a}{a}
\acroindefinite{PPO}{a}{a}
\acroindefinite{RF}{an}{a}
\acroindefinite{SE}{an}{a}
\acroindefinite{SINR}{an}{a}
\acroindefinite{ORU}{an}{an}
\acroindefinite{UE}{a}{a}
\acroindefinite{ETE}{an}{an}
\acroindefinite{AP}{an}{an}
\acroindefinite{QOS}{a}{a}
\acroindefinite{TDD}{a}{a}
\acroindefinite{OFDM}{an}{an}
\acroindefinite{MMSE}{an}{a}
\acroindefinite{PMMSE}{a}{a}
\acroindefinite{AWGN}{an}{an}
\acroindefinite{DFT}{a}{a}
\acroindefinite{GOPS}{a}{a}
\acroindefinite{MLP}{an}{a}
\acroindefinite{SL}{an}{a}
\acroindefinite{LLM}{an}{a}
\acroindefinite{MHA}{an}{a}
\acroindefinite{FFN}{an}{a}
\acroindefinite{ONU}{an}{an}
\acroindefinite{NRTRIC}{a}{a}
\acroindefinite{PHY}{a}{a}
\acroindefinite{EARL}{an}{an}
\acroindefinite{EACRL}{an}{an}
\acroindefinite{EACTRL}{an}{an}
\end{acronym}